\documentclass[pdflatex,sn-mathphys-num, iicol]{sn-jnl}

\usepackage{graphicx}%
\usepackage{multirow}%
\usepackage{amsmath,amssymb,amsfonts}%
\usepackage{amsthm}%
\usepackage{mathrsfs}%
\usepackage[title]{appendix}%
\usepackage{xcolor}%
\usepackage{textcomp}%
\usepackage{manyfoot}%
\usepackage{booktabs}%
\usepackage{algorithm}%
\usepackage{algorithmicx}%
\usepackage{algpseudocode}%
\usepackage{listings}%

\theoremstyle{thmstyleone}%
\theoremstyle{thmstyletwo}%

\theoremstyle{thmstylethree}%

\begin{document}

\title[Numerical computational of Newtonian noise]{pySeisNN–A computational framework for numerical modeling of Newtonian noise in layered media for surface and underground gravitational-wave detectors}


\author*[1]{\fnm{Soumen} \sur{Koley}}\email{skoley@uliege.be}

\author[1]{\fnm{Hadrien} \sur{Michel}}\email{hadrien.michel@uliege.be}
\equalcont{These authors contributed equally to this work.}

\author[1]{\fnm{Frederic} \sur{Nguyen}}\email{f.nguyen@uliege.be}
\equalcont{These authors contributed equally to this work.}

\author[2]{\fnm{Maxime} \sur{Fays}}\email{maxime.fays@uliege.be}
\equalcont{These authors contributed equally to this work.}

\affil*[1]{\orgdiv{Urban and Environmental Engineering}, \orgname{University of Liege}, \orgaddress{\street{B52/3 Allée de la Découverte 9}, \city{Liege}, \postcode{4000}, \country{Belgium}}}

\affil[2]{\orgdiv{Space sciences \& Technologies for Astrophysics Research Institute}, \orgname{University of Liege}, \orgaddress{\street{B5a Sart Tilman}, \city{Liege}, \postcode{4000}, \country{Belgium}}}


\abstract{Seismic Newtonian noise, caused by gravitational coupling between seismic density perturbations and interferometer test masses is expected to limit the low-frequency sensitivity of third-generation gravitational-wave detectors such as the Einstein Telescope. Analytical predictions typically rely on homogeneous full-space or half-space approximations and idealized seismic wavefields, limiting their applicability to realistic, stratified geophysical environments. We present \texttt{pySeisNN}, a numerical framework for computing Newtonian noise in arbitrarily layered one-dimensional Earth models. The method combines frequency-domain Green's functions computed using \texttt{QSEIS} with stochastic synthesis of seismic displacement fields generated by vertical and horizontal forces acting on the free surface. Newtonian acceleration is evaluated through adaptive spatial integration of bulk and boundary contributions around underground cavities. We validate the method against analytical and semi-analytical predictions for deterministic and stochastic body waves and Rayleigh waves in homogeneous media. We then investigate full wavefields for different surface-source distributions in homogeneous and layered half-spaces, using a geophysical model informed by observations at an Einstein Telescope candidate site. The simulations show that source distribution and stratification influence seismic correlations, surface-to-depth attenuation, and Newtonian-noise predictions. In particular, we demonstrate that different source configurations can produce substantially different underground seismic amplitudes and Newtonian-noise predictions, even for the same Earth model. These findings motivate joint constraints on geophysical structures and seismic sources and establish \texttt{pySeisNN} as an efficient tool for exploring uncertainties in underground Newtonian-noise predictions and cancellation.}


\maketitle

\section{Introduction}
\label{Sec1}
\begin{figure}[h!]
\centering
\includegraphics[width=0.4\textwidth]{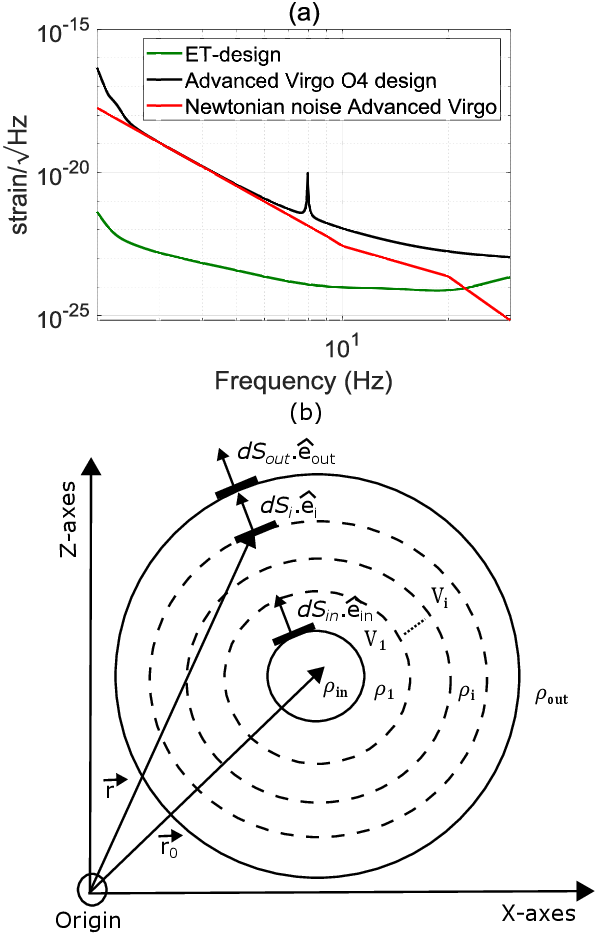}
\caption{(a) Comparison of the Advanced Virgo O4 design sensitivity (black) and the ET design sensitivity (green). The red curve shows an estimate of the Newtonian-noise contribution for Advanced Virgo. Its comparison with the ET target illustrates why environmental gravitational noise is a major concern for detectors seeking substantially improved low-frequency sensitivity. (b) Schematic illustration of the Newtonian-noise formalism in a layered medium. The test-mass is located at position $\mathbf{r}_0$ enclosed in a spherical cavity with density $\rho_{in}$, while the seismic displacement field $\mathbf{u}(\mathbf{r},t)$ perturbs mass elements at position $\mathbf{r}$. The vector $\mathbf{R}=\mathbf{r}-\mathbf{r}_0$ connects the test-mass to a generic volume element within the integration domain. Concentric dashed shells represent surfaces $S_i$ where the density jumps from $\rho_i$ to $\rho_{i+1}$. The Newtonian acceleration is obtained by integrating the dipole volume term over the constant density volumes $V_i$ and subtracting the surface contributions evaluated on the outer boundaries $S_{\mathrm{out}}$ and $S_{\mathrm{in}}$, with outward normals $\hat{\mathbf{e}}_{\mathrm{out}}$ and $\hat{\mathbf{e}}_{\mathrm{in}}$, respectively.}
\label{Fig1}
\end{figure}

The Einstein Telescope (ET) aims to extend the reach of ground-based gravitational-wave astronomy by improving strain sensitivity and pushing the observable frequency band down to a few hertz \cite{punturo2010einstein,sathyaprakash2012scientific}. This advance will open new opportunities to investigate compact binaries and the formation of black holes across cosmic history \cite{maggiore2020science}, but it also makes environmental gravitational disturbances increasingly important. In particular, seismic Newtonian noise (NN) arises when propagating seismic waves redistribute the mass surrounding an interferometer's test masses through density perturbations and the displacement of material boundaries \cite{harms2015terrestrial}. Unlike the direct mechanical coupling of ground motion, which can be reduced through seismic isolation, this gravitational interaction cannot be shielded by conventional isolation systems \cite{beccaria1998relevance,matichard2015seismic}. Estimates based on Rayleigh-wave models and seismic observations at surface interferometers show that environmental gravitational fluctuations would present a severe limitation to an ET-like detector operating under comparable surface conditions \cite{singha2021characterization}. This concern is illustrated in Figure~\ref{Fig1}(a), where the estimated NN for Advanced Virgo \cite{acernese2015advanced} lies well above the ET design target over part of the low-frequency band. ET is therefore envisioned as an underground observatory, with test masses hosted inside cavities located at depths of about $250\,\mathrm{m}$ to suppress the contribution from surface waves. Nevertheless, body waves and residual surface-wave motion can still generate gravitational perturbations that compromise its low-frequency sensitivity \cite{harms2009gravity,harms2022lower}.

Most analytical estimates of seismic NN consider idealized body-wave fields in homogeneous full spaces or Rayleigh waves in homogeneous half-spaces \cite{harms2015terrestrial}. These formulations provide valuable physical insight and have been widely used to estimate the impact of NN on astrophysical searches with ET \cite{di2025impact} and hence design seismic arrays for NN cancellation \cite{badaracco2019optimization,badaracco2024joint}. Their assumptions, however, become restrictive for underground detectors. Real sites contain geological layering, contrasts in seismic velocity and density, and variations in intrinsic attenuation, all of which influence the seismic field at depth. Moreover, ambient seismic motion originates from natural and anthropogenic sources distributed over different distances and directions, producing mixtures of surface and body waves. Some of these noise sources can be deterministic like railway tracks, bridges, windmills \cite{diaferia2025seismic}, whereas others can be constructed using a stochastic distribution of forces acting on the surface of the Earth. Measurements at candidate ET sites reveal surface-to-depth attenuation and seismic correlations that can differ markedly from homogeneous-medium expectations \cite{koley2022surface,di2021seismological}. A model that reproduces the observed surface motion may therefore fail to describe the underground wavefield, while different combinations of geology and source distribution can yield different NN predictions. Reliable site-specific estimates require a framework in which these assumptions can be varied and tested against independent seismic observations.

In this work, we introduce \texttt{pySeisNN}, an open-source numerical framework for evaluating NN in horizontally layered geological media. Frequency-domain Green's functions computed with \texttt{QSEIS} \cite{wang1999simple} describe the response of the layered medium to vertical and horizontal point forces at the free surface. Their stochastic superposition generates seismic displacement fields for prescribed source distributions without restricting the wavefield to purely Rayleigh- or body-wave motion. The associated gravitational acceleration is computed through numerical integration of bulk and boundary contributions. An adaptive spatial discretization concentrates resolution near the test masses and cavity boundaries, while allowing economical integration farther away. The framework accommodates spherical and cuboidal cavities, including configurations with multiple cavities.

We validate the displacement and NN calculations against analytical and semi-analytical results for body and Rayleigh waves in homogeneous media, before examining full wavefields generated by distributed surface forces. We then apply the method to an illustrative layered model motivated by seismic observations in the Euregio--Meuse--Rhine region, a candidate location for ET. Comparisons between distant and locally distributed seismic sources show how source geometry and geological structure affect surface-to-depth attenuation and the resulting NN. Rather than providing a definitive noise budget for a particular site, this application demonstrates why underground NN predictions must be constrained by more than surface displacement amplitudes alone, and how \texttt{pySeisNN} can support future uncertainty studies.

The remainder of the paper is organized as follows. Section~2 summarizes the NN formalism and its frequency-domain representation. Section~3 describes Green's-function generation and the synthesis of seismic displacement fields. Section~4 presents the spatial discretization and numerical evaluation of Newtonian acceleration. Section~5 contains the analytical benchmarks and validation tests. Section~6 applies the method to a representative layered model, and Section~7 discusses the implications, limitations, and possible extensions of the framework before presenting the conclusions.

\section{Newtonian Noise Formalism in Layered Media}
\label{Sec2}
We derive a general expression for the Newtonian acceleration acting on a test mass located at an arbitrary position $\mathbf{r}_0$ inside a medium with piecewise constant density. Figure~\ref{Fig1}(b) illustrates the geometric setup of the problem: a test-mass embedded within a stratified medium composed of concentric shells of constant densities, with the innermost cavity of density $\rho_{in}$ representing the local environment of the test-mass, which can be air or vacuum. The concentric shells indicate regions over which the volume contributions to the gravitational perturbation are evaluated and the solid lines represent the inner and outer integration boundaries which introduces the surface contributions. The derivation presented below is exact and applies to an arbitrary number of internal density interfaces. It forms the basis of the numerical implementation described later.\\
The Newtonian acceleration at $\mathbf{r}_0$ due to density perturbations $\delta \rho(\mathbf{r},t)$ is
\begin{equation}
\delta \mathbf{a}(\mathbf{r}_0,t)
= G \int_V \delta \rho(\mathbf{r},t) \frac{\mathbf{r} -\mathbf{r}_0}{|\mathbf{r}-\mathbf{r}_0|^3}
\, dV .
\end{equation}
We define the kernel
\begin{equation}
\mathbf{K}(\mathbf{r},\mathbf{r}_0) = \frac{\mathbf{r}-\mathbf{r}_0}{|\mathbf{r}-\mathbf{r}_0|^3}.
\end{equation}
In linear elasticity the density perturbation originating from the seismic displacement field $\boldsymbol{\xi}$ is
\begin{equation}
\delta \rho = - \nabla \cdot (\rho \boldsymbol{\xi}),
\end{equation}
so that
\begin{equation}
\delta \mathbf{a} = - G \int_V \nabla \cdot (\rho \boldsymbol{\xi}) \, \mathbf{K} \, dV .
\end{equation}
Expanding the divergence gives
\begin{equation}
\delta \mathbf{a} = - G \int_V \rho (\nabla \cdot \boldsymbol{\xi}) \mathbf{K} \, dV - G \int_V (\boldsymbol{\xi} \cdot \nabla \rho) \mathbf{K} \, dV .
\label{divGrad}
\end{equation}
Corresponding to the spherically layered medium with piecewise constant densities $\rho_i$ (Figure \ref{Fig1}(b)), the density gradient is localized at the spherical interfaces $S_i$:
\begin{equation}
\nabla \rho = \sum_i (\rho_i - \rho_{i-1}) \delta(|\mathbf{r} - \mathbf{r}_0 - \mathbf{r}_i|)\mathbf{e}_i,
\end{equation}
where $\mathbf{e}_i$ denotes the outward normal at each surface $S_i$, which is located at the position vector $\mathbf{r}_i$ with respect to the test-mass. Substituting into the second term yields pure surface contributions,
\begin{equation}
\delta \mathbf{a}_{\nabla \rho} = - G \sum_i (\rho_i - \rho_{i-1}) \int_{S_i} (\boldsymbol{\xi} \cdot \mathbf{e}_i)
\mathbf{K}
\, dS .
\end{equation}
We now treat the first term. Inside each region of constant density $\rho_i$ we use the identity
\begin{equation}
(\nabla \cdot \boldsymbol{\xi}) \mathbf{K} = \nabla \cdot (\boldsymbol{\xi}\mathbf{K}) - (\boldsymbol{\xi} \cdot \nabla)\mathbf{K}.
\end{equation}
Substituting and applying Gauss’ theorem gives
\begin{equation}
\delta \mathbf{a} = G \sum_i \rho_i \int_{V_i} (\boldsymbol{\xi} \cdot \nabla)\mathbf{K} \, dV
+ \text{surface terms}.
\end{equation}
Carrying out the algebra explicitly shows that all internal interface terms cancel exactly when the two contributions are combined, the exact Newtonian acceleration therefore takes the form
\begin{equation}
\begin{split}
\delta \mathbf{a}(\mathbf{r}_0,t) ={}& G \sum_i \rho_i \int_{V_i} (\boldsymbol{\xi} \cdot \nabla)\mathbf{K} \, dV \\
&+ G \rho_{\text{in}} \int_{S_{\text{in}}} (\boldsymbol{\xi} \cdot \mathbf{n}) \mathbf{K} \, dS \\
&- G \rho_{\text{out}} \int_{S_{\text{out}}} (\boldsymbol{\xi} \cdot \mathbf{n}) \mathbf{K} \, dS .
\end{split}
\label{totNN}
\end{equation}
Here $\rho_{\text{in}}$ and $\rho_{\text{out}}$ denote the densities of the media outside the respective integration boundaries. Internal density jumps do not appear in the final expression. We now make the dipole structure explicit. The gradient of the kernel is
\begin{equation}
\nabla \mathbf{K}
=
\frac{1}{|\mathbf{R}|^3} \left[ \mathbf{I} - 3 \frac{\mathbf{R}\mathbf{R}}{|\mathbf{R}|^2} \right],
\qquad
\mathbf{R}=\mathbf{r}-\mathbf{r}_0 .
\end{equation}
Contracting with $\boldsymbol{\xi}$ yields
\begin{equation}
(\boldsymbol{\xi}\cdot\nabla)\mathbf{K} = \frac{1}{| \mathbf{R}|^3} \left[ \boldsymbol{\xi} -
3(\hat{\mathbf{R}}\cdot\boldsymbol{\xi})\hat{\mathbf{R}}
\right],
\end{equation}
where $\hat{\mathbf{R}}=\mathbf{R}/|\mathbf{R}|$. The volume contribution therefore becomes
\begin{equation}
\delta \mathbf{a}_{\text{dipole}} = G \sum_i \rho_i \int_{V_i} \frac{ \boldsymbol{\xi} - 3(\hat{\mathbf{R}}\cdot\boldsymbol{\xi})\hat{\mathbf{R}}
}{|\mathbf{R}|^3} \, dV .
\label{dipoleVolNN}
\end{equation}
This is the dipole bulk term used in the numerical implementation. The full Newtonian acceleration is thus composed of a dipole-type volume integral over each density layer, a surface term at the inner cavity boundary, and a surface term at the outer truncation radius. Because the derivation relies only on piecewise constant density and Gauss’ theorem, it generalizes immediately to any number of concentric layers. In practical applications, each geological layer is representative of the spherical shells used in the derivation, and the total Newtonian acceleration is obtained by summing the dipole contribution over all layers with the appropriate surface corrections at the inner cavity and outer truncation boundaries.
\section{Numerical framework for displacement field simulation}
Accurate simulation of the displacement field within a one-dimensional layered medium is a prerequisite for reliable NN estimation. In the proposed framework we construct the displacement field in a horizontally layered medium from precomputed frequency-domain Green's functions. In this context, the Green’s function represents the frequency-domain displacement response of the medium to a unit impulsive force applied at the surface. All Green’s functions are computed for zero source–receiver azimuth, i.e. with the receiver aligned along a reference horizontal axis. Displacements for arbitrary source–receiver geometries are subsequently obtained by spectral convolution with the prescribed source functions followed by coordinate rotations, as described in Section~\ref{dispGen}. This separates the deterministic response of the geological model from the stochastic excitation of seismic sources and allows the same Green's-function database to be reused across multiple realizations.

\subsection{Green's function database generation}
\label{GFDatabase}
For each layered model, \texttt{QSEIS} is used to calculate the response to unit vertical and horizontal point forces at the free surface. Owing to the cylindrical symmetry of the medium, five displacement components are relevant, namely $G^{(v,z)}$ and $G^{(v,r)}$ for vertical forcing, and $G^{(h,z)}$, $G^{(h,r)}$, and $G^{(h,t)}$ for horizontal forcing. Here $z$, $r$, and $t$ denote vertical, radial, and transverse displacements. The Green's functions are tabulated over frequency, source--receiver distance, and receiver depth. Responses for arbitrary horizontal source--receiver orientations are obtained by rotating the radial and transverse components into the Cartesian coordinate system. The frequency sampling is set by the analysis band, typically $2$--$8\,\mathrm{Hz}$ in steps of $0.1\,\mathrm{Hz}$. Spatial sampling is adapted to the shortest relevant wavelengths in each layer. For layer $i$, extending from depth $d_{i-1}$ to $d_i$, we define $c_{\min}(f)=\min\!\big[v_R(f),v_L(f)\big]$, where $v_R$ and $v_L$ are the Rayleigh- and Love-wave phase velocities. We select $f_i$ as the highest frequency in the analysis band for which the approximate surface-wave penetration depth $\lambda_{\mathrm{frac}}c_{\min}(f)/f$ falls within that layer, taking $f_i=f_{\max}$ if no frequency satisfies this criterion. The sampling interval is then
\begin{equation}
\Delta_i=\frac{1}{\lambda_{\mathrm{res}}}
\min\left[\frac{c_{\min}(f_i)}{f_i},
\frac{v_{S,i}}{f_{\max}}\right],
\label{eq:GF_sampling}
\end{equation}
where $v_{S,i}$ is the S-wave speed, $\lambda_{\mathrm{frac}}=1/3$, and $\lambda_{\mathrm{res}}=9$ is the adopted number of samples per wavelength. Radial offsets cover the required source--receiver separations, and the depth grid includes each geological interface without duplication. Linear interpolation between adjacent Green's functions is employed at receiver depths not explicitly sampled by the database. Given the spatial resolution adopted here, with nine samples per minimum wavelength, this approach is consistent with established
Green's-function interpolation practices \cite{heimann2019python}.

\subsection{Stochastic source synthesis}
Two complementary source representations are used, each pertaining to the case where the numerical framework is applied. Stochastic surface forces, combined with the layered-medium Green's functions, are used to
synthesize ambient seismic wavefields following established distributed-source approaches \cite{lawrence2013numeric}. Different spatial source distributions, including local and annular configurations, are considered to investigate their influence on the displacement field and the resulting NN. Idealized body- and Rayleigh-wave fields are constructed separately for analytical validation of the numerical quadrature and integrations performed for NN estimation in a homogeneous medium.

\subsubsection{Surface-force sources}
\label{surfSource}
For each realization, $N_{\mathrm{src}}$ point forces are placed at $z=0$ with positions drawn from a prescribed source regions as mentioned earlier. Each source can have vertical ($v$) and horizontal ($h$) components with complex spectral coefficients
\begin{equation}
 A_m^{(q)}(f)=a_m^{(q)}(f)e^{i\phi_m^{(q)}(f)},
 \qquad q\in\{v,h\}.
\end{equation}
The amplitudes are drawn from a prescribed uniform interval, while the phases are independently uniform on $[0,2\pi)$. The two forcing components are statistically independent in the simulations considered here. Horizontal-force azimuths are also drawn uniformly from $[0,2\pi)$. However, these settings are not strict, and the framwork remains flexible to deterministic sources with desired forcing-type, amplitude and phase characteristics. The final displacements from the prescribed source distributions are assembled using the rotated Green's-function components described in Section~\ref{dispGen}.

\subsubsection{Body-wave fields for validation}
\label{bodySource}
For the homogeneous-medium benchmarks, we superpose plane P and S waves with isotropically distributed propagation directions and independent complex amplitudes. P-waves are longitudinal pressure waves with particle displacement parallel to the propagation direction, whereas S-wave polarization is perpendicular to it (transverse shear waves), with wavenumbers $k_P=2\pi f/v_P$ and $k_S=2\pi f/v_S$. The relative P- and S-wave powers are prescribed independently of the numbers of waves in each ensemble. Similar to the surface force models, the numerical framework is flexible to accommodate single waves or a stochastic distribution of it.

\subsubsection{Rayleigh-wave fields for validation}
\label{raySource}
A separate homogeneous-half-space benchmark is constructed from plane Rayleigh waves with uniformly distributed horizontal propagation azimuths and independent random complex coefficients. Each wave has radial and vertical displacement components defined by the traction-free Rayleigh eigenfunctions, which decay with depth. With $k=2\pi f/v_R$, the two vertical decay rates are
\begin{equation}
\label{afbf}
 a=k\sqrt{1-(v_R/v_P)^2},\qquad
 b=k\sqrt{1-(v_R/v_S)^2}.
\end{equation}
The Rayleigh-wave displacement field is constructed from the superposition of evanescent P- and SV-wave contributions, whose relative amplitudes are determined by the traction-free boundary conditions at the surface. The corresponding radial and vertical eigenfunctions
describe the elliptical particle motion and its decay with depth, following the classical formulation of Aki and Richards \cite[Sec.~5.3]{aki2002quantitative}. For each plane wave, the radial displacement is rotated into the Cartesian coordinates according to its
propagation azimuth, and the contributions from all waves are summed with their respective stochastic amplitudes and phases. Similar to the body-wave model, this pure Rayleigh-wave construction is used exclusively
for analytical validation.

\subsection{Displacement field construction for layered media}
\label{dispGen}
The full displacement field is synthesized by superposing the responses to the stochastic surface forces introduced in Section~\ref{surfSource}. For source $m$ located at $(x_m,y_m,0)$, let $r_m$ and $\theta_m$ denote the horizontal source--receiver distance and azimuth. The five \texttt{QSEIS} Green's functions are interpolated in offset and depth and transformed from radial--transverse to Cartesian coordinates. For vertical forcing, the resulting components are
\begin{align}
\xi^{(v,x)}_{m} &= A_m^{(v)} G^{(v,r)}(r_m,z,f)\sin\theta_m, \nonumber\\
\xi^{(v,y)}_{m} &= A_m^{(v)} G^{(v,r)}(r_m,z,f)\cos\theta_m, \nonumber\\
\xi^{(v,z)}_{m} &= -A_m^{(v)} G^{(v,z)}(r_m,z,f).
\label{eqn30}
\end{align}
The negative sign converts the positive-down vertical convention of \texttt{QSEIS} to the positive-up convention adopted here. For a horizontal force acting along azimuth $\alpha_m$, defining $\beta_m=\alpha_m-\theta_m$, the corresponding components are
\begin{align}
\xi^{(h,x)}_{m} &= A_m^{(h)}\!\left[
G^{(h,r)}(r_m,z,f)\sin\beta_m
+G^{(h,t)}(r_m,z,f)\cos\beta_m
\right], \nonumber\\
\xi^{(h,y)}_{m} &= A_m^{(h)}\!\left[
G^{(h,r)}(r_m,z,f)\cos\beta_m
-G^{(h,t)}(r_m,z,f)\sin\beta_m
\right], \nonumber\\
\xi^{(h,z)}_{m} &= -A_m^{(h)}G^{(h,z)}(r_m,z,f).
\label{eqn31}
\end{align}
The displacement field at any receiver position is then obtained by linear superposition,
\begin{equation}
\boldsymbol{\xi}(x,y,z,f)=\sum_{m=1}^{N_{\mathrm{src}}}
\left[\boldsymbol{\xi}^{(v)}_m+\boldsymbol{\xi}^{(h)}_m\right].
\label{totDispFullField}
\end{equation}
Unlike the idealized validation fields, this construction retains the full layered-medium response contained in the Green's functions, including surface-wave, body-wave, and near-field contributions.
\begin{figure*}[ht]
\centering
\includegraphics[width=0.9\textwidth]{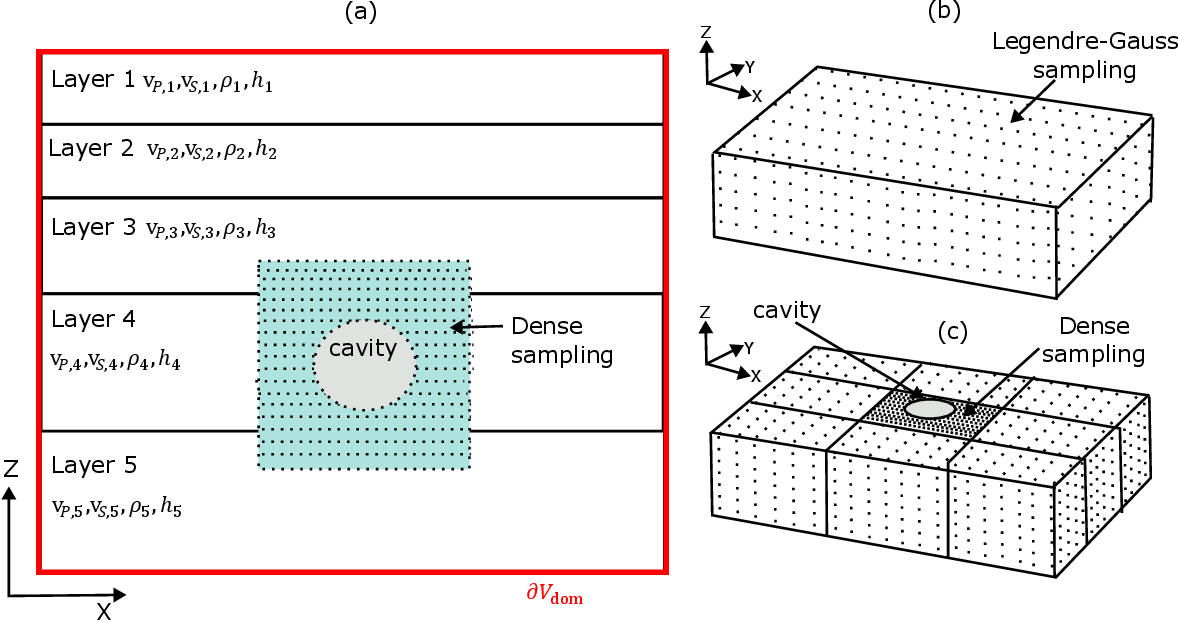}
\caption{Schematic illustration of the integration-domain decomposition in a layered medium. (a) Example of a five-layered medium containing a spherical cavity, showing the cavity-containing refinement region and the overall integration domain $V_{\mathrm{dom}}$. (b) A layer that does not intersect the refinement region is represented by a single block and discretized using Legendre--Gauss quadrature. (c) A layer intersecting the refinement region is partitioned into a central block, where adaptive Cartesian sampling is employed, and surrounding blocks evaluated using Legendre--Gauss quadrature.}
\label{Fig2}
\end{figure*}

\section{Numerical evaluation of the Newtonian acceleration}
\label{NNFrame}
Following the displacement field simulation either from the analytical formulations of body and Rayleigh waves in a homogeneous half-space or from the full surface-source solution in a layered medium, the Newtonian acceleration is evaluated by numerical integration of the seismic displacement field over the geological layers and the relevant boundaries. Spatial discretization must adequately resolve the spatial variation of the seismic displacement field within each geological layer, while providing sufficiently fine sampling near the test masses and cavity boundaries, where the gravitational kernel varies rapidly. We therefore combine locally refined, piecewise-uniform Cartesian integration around cavities with Legendre--Gauss quadrature in the surrounding volume. Each geological layer $\ell$ is assigned a background spacing $h_{\mathrm{BG},\ell}$ based on the shortest relevant seismic wavelengths same as the criterion described in Section \ref{GFDatabase}. Since the gravitational dipole kernel varies approximately as $R^{-3}$, wavelength-based sampling alone is inadequate near the test masses. Requiring its first-order fractional variation over one background interval to be of order $\eta$ gives the approximate refinement distance
\begin{equation}
R_{\mathrm{ref},c}=\frac{3h_{\mathrm{BG},c}}{\eta},
\label{eq:refineRadius}
\end{equation}
where $h_{\mathrm{BG},c}$ is the spacing in the layer containing cavity $c$. A smaller value of $\eta$ therefore increases the spatial extent of the refined region. The influence of this parameter on the accuracy of the numerical NN estimates is examined separately through comparisons with analytical and semi-analytical solutions in the next section.

\begin{figure*}[t]
\centering
\includegraphics[width=\textwidth]{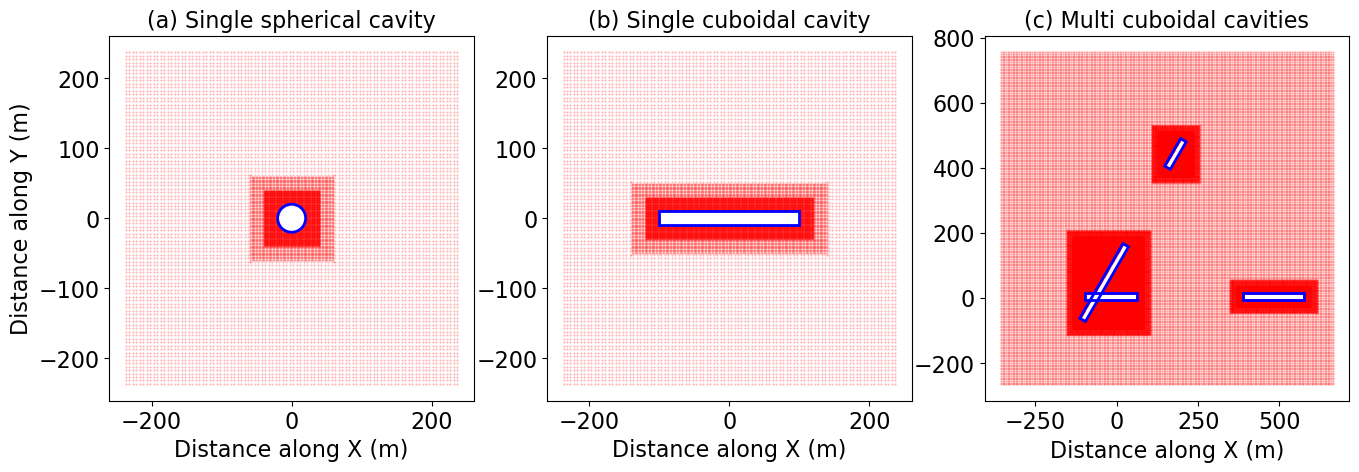}
\caption{Adaptive horizontal integration grids at the cavity depth for (a) a spherical cavity, (b) a cuboidal cavity, and (c) multiple rotated cuboidal cavities. Red points denote integration locations and blue outlines indicate cavity boundaries. Resolution increases near the cavities while remaining coarser farther away.}
\label{Fig3}
\end{figure*}
The actual refinement extent is determined by the cavity geometry and the test-mass position. For a sphere, the minimum distance to the cavity wall sets an isotropic extension. For a cuboid, distances to its six faces are evaluated separately in the cavity's local coordinates, permitting asymmetric refinement and arbitrary horizontal orientations. For each wall, the extension beyond the cavity is
\begin{equation}
w_{\mathrm{ref}}=\max\!\left(w_{\min},R_{\mathrm{ref},c}-d_{\mathrm{wall}}\right),
\label{eq:wallRefine}
\end{equation}
where $d_{\mathrm{wall}}$ is the distance from the test mass to the corresponding cavity wall, and $w_{\min}$ is a prescribed minimum refinement extension. When a cavity contains multiple test masses, the largest required extension is used for each face. Cavities without a test mass receive the minimum extension. Using these refinement extents, an axis-aligned rectangular refinement box is constructed around each cavity. As mentioned before, for spherical cavities this box encloses the sphere together with its refinement extension, whereas for cuboidal cavities it encloses the expanded and if needed, the rotated cuboidal geometry. The integration domain is then partitioned into cuboidal blocks according to the intersections between the geological layers and these refinement boxes. A schematic illustration of this block decomposition is presented in Fig.~\ref{Fig2}. For each layer intersected by one or more refinement boxes, a common enclosing box is constructed from their combined spatial extents. Its horizontal boundaries define a $3\times3$ partition, yielding a central cavity-containing region and up to eight surrounding rectangular blocks (panel (c) in Figure~\ref{Fig2}). Layer 4 in Figure~\ref{Fig2}(a) presents this 9-block structure. Additional subdivisions in depth are introduced where necessary to separate the refined region from the remainder of the layer. Layers 3 and 5 in Figure~\ref{Fig2}(a) present an example of this scenario where the layers are decomposed into 10 blocks. Layers that do not intersect the refinement regions are treated as single blocks (panel (b) in Figure \ref{Fig2}). Layers 1 and 2 in the Figure~\ref{Fig2}(a) resembles this scenario.

Within cavity-containing blocks, the Cartesian sampling is refined in discrete steps towards the cavity walls. This implies that the relatively coarse background spacing $h_{\text{BG},l}$ prescribed outside the cavity-containing blocks gradually decreases to dense sampling as it reaches the cavity walls. Coarse cells are replaced by smaller cells only where needed, and partially intersected cells are subdivided so that no integration volume is omitted or counted twice. Quadrature nodes lie at the cell centers, with three-dimensional weights formed from the horizontal cell areas and the corresponding depth intervals. The depth sampling is likewise finer near cavities and coarser farther away. Neighboring or  overlapping cavity footprints are grouped locally, while separated cavities retain distinct regions of fine sampling. Integration points inside the actual spherical or rotated cuboidal cavities are excluded by geometrical tests in their appropriate coordinate systems. Figure~\ref{Fig3} illustrates the resulting discretization for the different cavity geometries.

Outside the refined regions, where the gravitational kernel varies more slowly, the displacement field is integrated with tensor-product Legendre--Gauss quadrature. The number of nodes is chosen consistently with the background sampling, with at least three points per coordinate direction. This avoids applying the much denser cavity quadrature throughout the full integration volume. In both regions, the dipole volume integral of Eq.~\ref{dipoleVolNN} becomes a weighted sum. For a block in layer $\ell$,
\begin{equation}
\begin{split}
\delta\mathbf{a}_{\mathrm{block}}(f)
=&\;G\rho_{\ell}\sum_q W_q\!\left[
\frac{\boldsymbol{\xi}_q(f)}{R_q^3}
-3\frac{\mathbf{R}_q\bigl(\mathbf{R}_q\cdot\boldsymbol{\xi}_q(f)\bigr)}{R_q^5}
\right]\\
&-\delta\mathbf{a}_{\mathrm{surf}}^{(V)}(f)
-\delta\mathbf{a}_{\mathrm{surf}}^{(H)}(f),
\end{split}
\end{equation}
where $W_q$ is the cell-volume weight or the product of the Gaussian quadrature weights. The relevant outer vertical and horizontal boundaries are integrated using the corresponding surface quadrature,
\begin{equation}
\delta\mathbf{a}_{\mathrm{surf}}^{(j)}(f)
=G\!\int_{\partial V^{(j)}}\!\rho(\mathbf{r})
\frac{\bigl(\mathbf{n}\cdot\boldsymbol{\xi}(\mathbf{r},f)\bigr)\mathbf{R}}{R^3}\,\mathrm{d}S,
\quad j\in\{V,H\}.
\label{eqn36-37}
\end{equation}
Artificial interfaces introduced by the block decomposition do not represent physical boundaries and are not added as surface terms. The total acceleration follows by summing over blocks and geological layers,
\begin{equation}
\delta\mathbf{a}_{\mathrm{tot}}(f)
=\sum_{\ell=1}^{L}\sum_{\mathrm{block}\in\ell}
\delta\mathbf{a}_{\mathrm{block}}(f).
\label{nnPerRea}
\end{equation}

Finally, assuming equal and uncorrelated acceleration contributions from the four test masses of a gravitational-wave detector (two input and two end test masses), the corresponding interferometer strain ASD is
\begin{equation}
\mathbf{h}_{\mathrm{NN}}(f)=\frac{2\mathbf{a}_{\mathrm{TM}}^{\mathrm{ASD}}(f)}{(2\pi f)^2L},
\label{eqn39}
\end{equation}
where $\mathbf{a}_{\mathrm{TM}}^{\mathrm{ASD}}$ denotes the acceleration ASD at one test mass and $L$ is the interferometer arm length. The factor of two accounts for the incoherent combination of the four test-mass contributions. This assumption of incoherent motion is strictly not necessary and the framework proposed here accommodates calculation of the Newtonian acceleration at multiple test masses when simultaneously excited by an incident seismic field. However, for matching the final output strain of the interferometer with existing work published using analytical formulations, such an assumption is desired.

\section{Analytical benchmarks and validation}
The accuracy of the NN calculation depends on both the displacement field supplied to the integrator and the numerical evaluation of its gravitational coupling. We test these separately, beginning with prescribed body waves whose Newtonian acceleration can be evaluated semi-analytically, and then turning to stochastic body- and Rayleigh-wave fields with known analytical ensemble predictions. The sequence is deliberately chosen so that a failure of the gravitational integrator can be distinguished from an incorrect description of the incident wavefield. These homogeneous-medium tests also establish a reference against which the more general surface-source wavefields presented later in this section, can be interpreted.

Unless stated otherwise, the test mass lies at the center of a spherical cavity of radius $20\,\mathrm{m}$. In the half-space calculations the cavity is $250\,\mathrm{m}$ below the free surface. The common elastic parameters are listed in Table~\ref{table1}. In this way, changes between benchmarks originate from the incident wavefield or the surrounding mass geometry, rather than from changes in the material properties. Intrinsic attenuation is included in the Green's-function full-wavefield simulations, but not in the idealized plane-wave benchmarks. All comparisons cover the frequency band $2$--$8\,\mathrm{Hz}$ at intervals of $0.1\,\mathrm{Hz}$.

\begin{table}[!ht]
\centering
\caption{Homogeneous-medium parameters used in the validation tests. The quality factors apply to the full-wavefield simulations.}
\label{table1}
\begin{tabular}{ccccc}
\hline
$v_P$ (km/s) & $v_S$ (km/s) & $\rho$ (kg/m$^3$) & $Q_P$ & $Q_S$ \\
\hline
4.0 & 2.0 & 2465 & 900 & 450 \\
\hline
\end{tabular}
\end{table}

For stochastic wavefields, the first part of the validation concerns the accuracy of the simulated seismic displacement field within the medium. Visual inspection at different depths and frequencies can reveal their general behavior, but it is not sufficient to establish whether their spatial relationships are reproduced correctly. Simulated displacement statistics are checked through component-wise correlations between two receiver positions $\mathbf r_a$ and $\mathbf r_b$,
\begin{equation}
 C_{ab}^{(i)}(f)=
 \frac{\sum_{n=1}^{N}\xi_{i,n}(\mathbf r_a,f)
                  \xi_{i,n}^{*}(\mathbf r_b,f)}
 {\sqrt{\left[\sum_{n=1}^{N}|\xi_{i,n}(\mathbf r_a,f)|^2\right]
        \left[\sum_{n=1}^{N}|\xi_{i,n}(\mathbf r_b,f)|^2\right]}},
 \label{ccSim}
\end{equation}

\begin{figure*}[t]
\centering
\includegraphics[width=\textwidth]{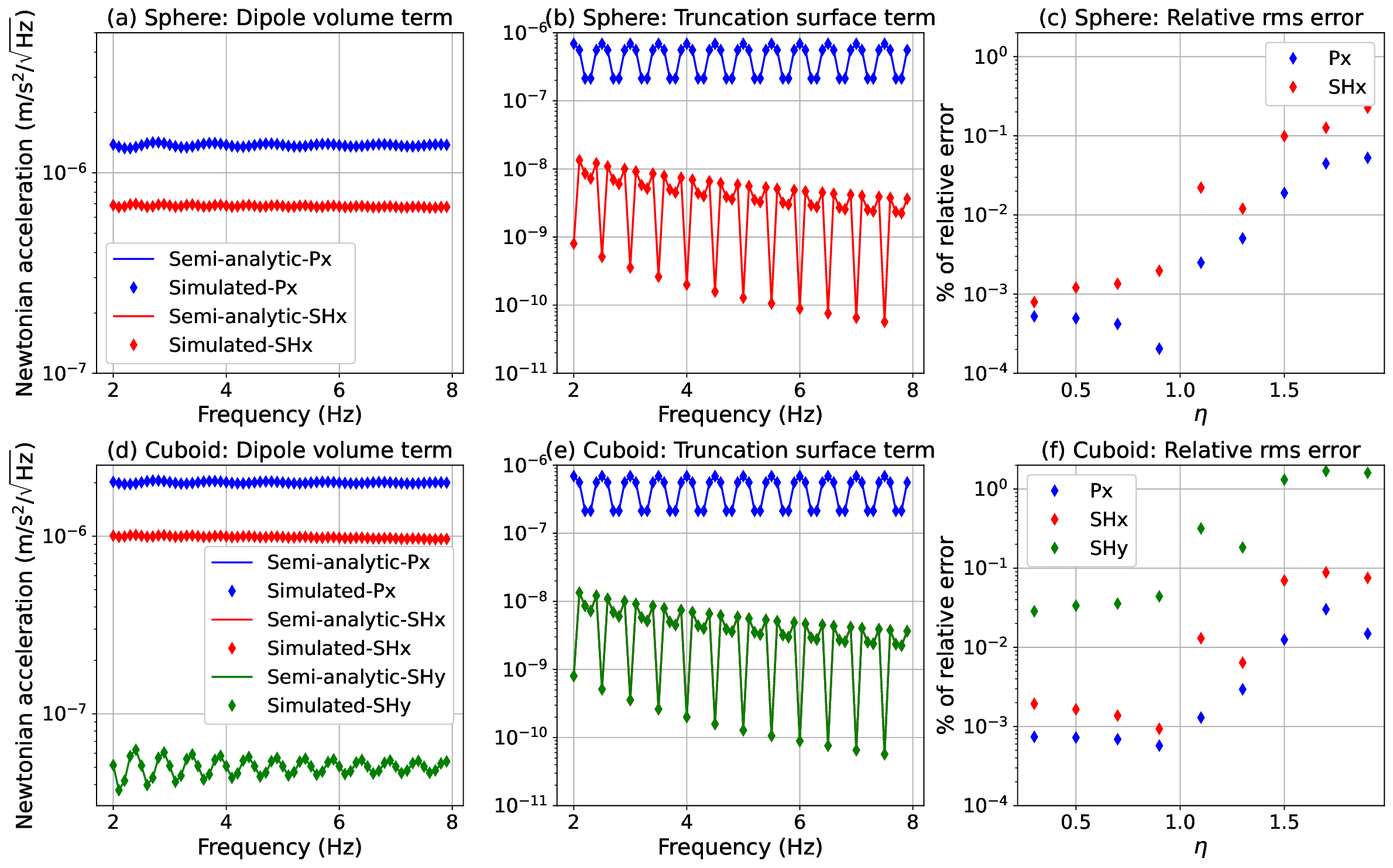}
\caption{Deterministic body-wave validation for a spherical cavity (top row) and a $100\times20\times20\,\mathrm{m}^3$ cuboidal cavity (bottom row) in homogeneous full-space. Panels (a), (b), (d), and (e) compare simulated (symbols) and semi-analytical (curves) dipole-volume and truncation-surface contributions for $\eta=0.5$. Panels (c) and (f) show the broadband relative rms errors over $2$--$8\,\mathrm{Hz}$ as a function of $\eta$. The cuboidal $\mathrm{SH}_y$ case reveals greater sensitivity to reduced refinement.}
\label{Fig4}
\end{figure*}
\noindent
where `*' denotes complex conjugation. The second part of the validation concerns the Newtonian acceleration. Section~\ref{NNFrame} describes its calculation for an individual realization, which is a superposition of wavefields exciting the medium from various directions and source locations. To compare the results from stochastic wavefields with analytical predictions or site-based estimates, we must combine the accelerations over multiple realizations and express them relative to a prescribed seismic displacement level. The analytical formulations presented in \cite{amann2020site} express the Newtonian acceleration in terms of the amplitude spectral density (ASD) $S_{\xi_i}(f)$ of a selected displacement component, measured either at the surface or underground. We therefore calculate the simulated displacement ASD at a position $(x,y,z)$ over $N$ realizations as
\begin{equation}
 S_{\xi_i}^{\mathrm{sim}}(f)=
 \sqrt{\frac{1}{N}\sum_{n=1}^{N}|\xi_{i,n}(f)|^2}.
 \label{eqn41}
\end{equation}
To match a target displacement ASD $S_{\xi_i}^{\mathrm{target}}(f)$, obtained from site measurements or any other chosen value, we introduce the frequency-dependent scaling factor $\mathrm{SF}(f)=S_{\xi_i}^{\mathrm{target}}(f)/S_{\xi_i}^{\mathrm{sim}}(f)$. The factor is determined from one reference displacement component and is not calculated independently for each component. This preserves the relative amplitudes of the simulated displacement components when the Newtonian acceleration is scaled. Note that using a single scaling factor across all components is consistent with the linear relation between seismic displacement field and the Newtonian acceleration. The resulting acceleration ASD along direction $i$ is then given by
\begin{equation}
    \delta a_{i}^{\mathrm{sim}}(f) = \mathrm{SF}\sqrt{\frac{\sum_{n=1}^N|\delta a_{i,n}(f)|^2}{N}},
    \label{aNNSim}
\end{equation}
where $\delta a_{i,n}(f)$ denotes the Newtonian acceleration in the $i^{\mathrm{th}}$ direction for realization $n$, computed using Eq.~\ref{nnPerRea}. Unless specified otherwise, the stochastic results use $N=500$ realizations.

\subsection{Body waves in homogeneous full-space and half-space}
We first isolate the gravitational integration from uncertainties in wavefield generation by imposing individual plane waves in a homogeneous full-space. The integration domain extends $8\,\mathrm{km}$ along each Cartesian direction, with the cavity at its centre. Although the surrounding medium is homogeneous, the finite integration box introduces outer truncation surfaces whose contributions must be treated consistently with the volume integral (Eqs.~ \ref{totNN} and \ref{dipoleVolNN} in Section~\ref{Sec2}). We compare the two contributions separately with the semi-analytical solutions given in Appendix~\ref{semi_analytic_cavity}. This is more stringent than checking only the total acceleration, where errors in the volume and surface terms could partially cancel.
\begin{figure*}[t]
\centering
\includegraphics[width=\textwidth]{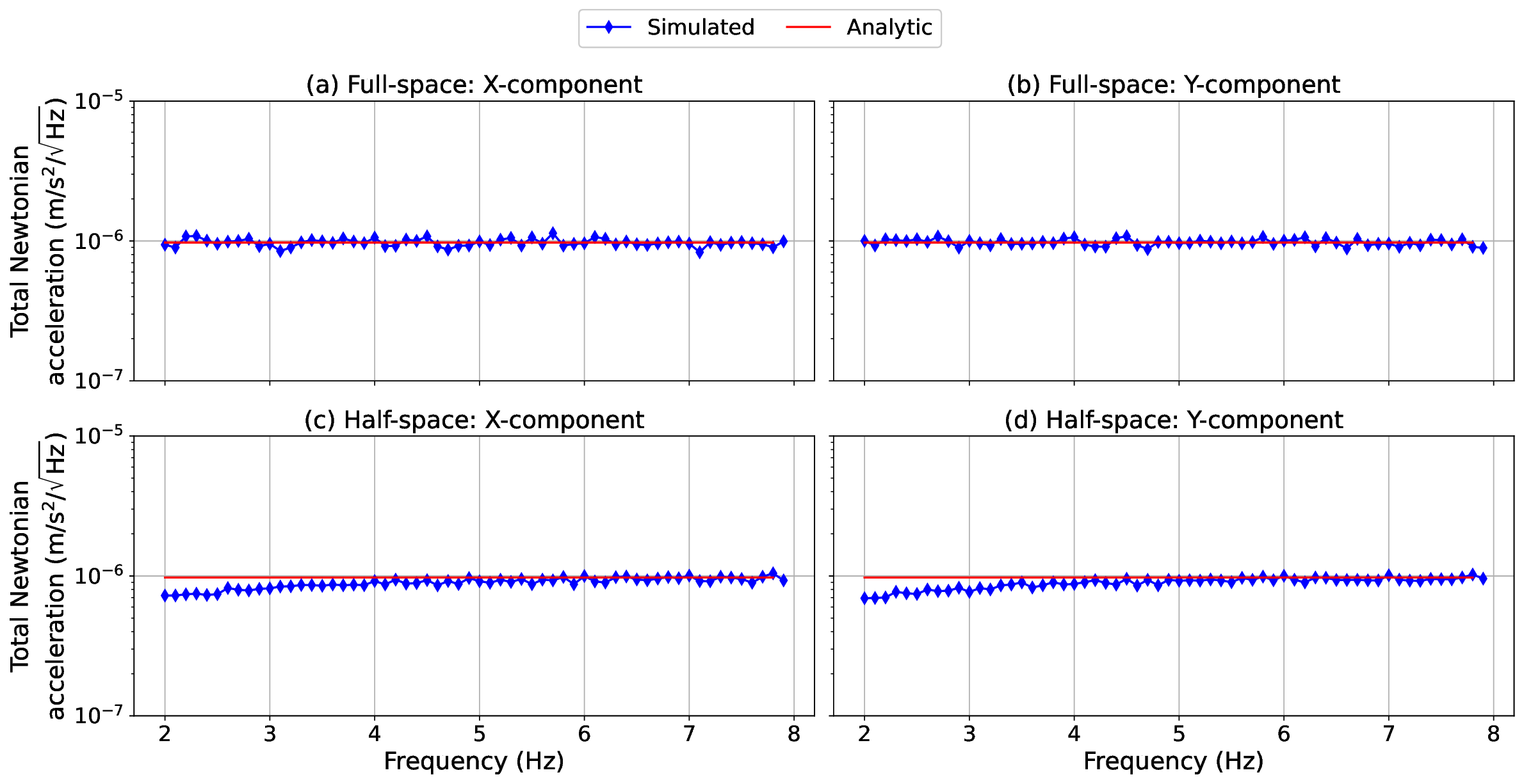}
\caption{Newtonian-acceleration ASDs from stochastic isotropic body waves in homogeneous full-space (a)--(b) and half-space (c)--(d). The left and right columns show the $x$ and $y$ components, respectively. Simulated values (blue) are compared with the full-space analytical prediction (red), using $p=1/3$ and a unit reference displacement ASD. The low-frequency departure in the half-space reflects the loss of the full-space mass symmetry.}
\label{Fig5}
\end{figure*}

A compressional wave propagating along $+x$ and polarized along $x$ ($\mathrm{P}_x$) tests the coupling to density changes induced by compression and dilation. A shear wave propagating along $+x$ and polarized along $y$ ($\mathrm{SH}_x$) provides a complementary test, since its displacement is divergence-free in the homogeneous bulk but still perturbs the mass distribution through boundary motion. Both waves have unit displacement amplitude, so that no additional ASD normalization is applied. The distinction between their physical couplings is important for this test. In the original density-perturbation description, compressional waves act through bulk density fluctuations, while a shear wave in a homogeneous medium has no compression-induced density perturbation. Nevertheless, the latter produces a nonzero gravitational response once the displaced cavity boundary is accounted for. The equivalent dipole-volume representation used in the numerical calculation must reproduce both contributions. For a spherical cavity, rotational symmetry makes these two cases representative of the corresponding wave types at other propagation azimuths.

The upper panels of Fig.~\ref{Fig4} show that the computed dipole-volume and truncation-surface terms closely reproduce their semi-analytical counterparts for the spherical cavity at $\eta=0.5$. The boundary contribution is generally smaller than the dipole-volume term, but it varies with frequency and must still be included because the full-space numerical domain is finite. The same agreement across physically different contributions gives confidence that the result does not depend on accidental cancellation. The effect of the refinement parameter becomes more informative when the cavity is no longer symmetric. We therefore repeat the test for a cuboid measuring $100\times20\times20\,\mathrm{m}^3$, with its long axis along $x$, and probe additionally with a shear wave propagating along $+y$ and polarized along $x$ ($\mathrm{SH}_y$). Whereas $\mathrm{SH}_x$ moves the material adjacent to walls only $10\,\mathrm{m}$ from the test mass, the displacement in $\mathrm{SH}_y$ is directed toward walls $50\,\mathrm{m}$ away. The weaker dipole-volume coupling for $\mathrm{SH}_y$ (Figure~\ref{Fig4}(d)) is therefore a consequence of cavity geometry rather than a change in the incident seismic amplitude. The numerical results reproduce this contrast as well as the corresponding truncation-surface contributions which stay the same for $\mathrm{SH}_y$ and $\mathrm{SH}_x$ wave types [Fig.~\ref{Fig4}(d)--(e)]. The cuboid therefore probes a feature absent from the spherical test, namely the directional dependence of the gravitational coupling on the distance to the material surrounding the test mass.

The relative rms errors in Figs.~\ref{Fig4}(c) and (f) show why the cuboidal test is important. For the sphere, the errors remain below $1\%$ over the explored refinement range, while for the elongated cuboid the $\mathrm{SH}_y$ error exceeds $1\%$ as $\eta$ is increased beyond approximately $1.5$. Reducing $\eta$ extends the finely sampled region and increases computational cost, so the optimal choice is a compromise between accuracy and efficiency. Since stochastic fields contain arbitrary propagation and polarization directions, we adopt the more conservative value $\eta=0.5$ for the remaining calculations. Thus, the deterministic tests establish both the accuracy of the bulk and outer-boundary integrations and a refinement choice that is not based solely on a spherical geometry.
\begin{figure*}[t]
\centering
\includegraphics[width=\textwidth]{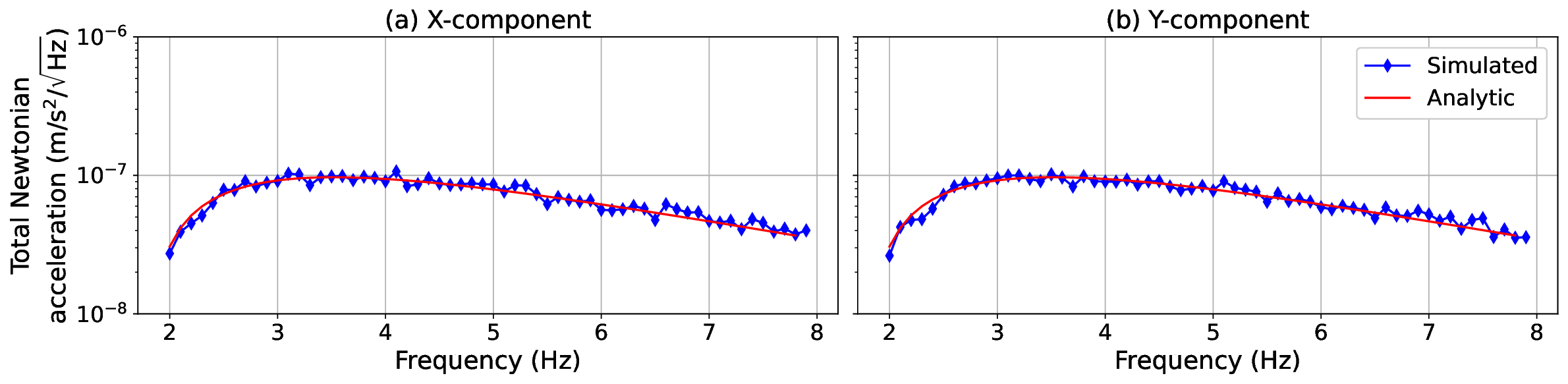}
\caption{Horizontal Newtonian-acceleration ASDs for an isotropic stochastic Rayleigh-wave field in a homogeneous half-space. Panels (a) and (b) show the $x$ and $y$ components. Simulated values (blue) are compared with the analytical prediction (red) for a spherical cavity at $250\,\mathrm{m}$ depth and a unit vertical surface-displacement ASD.}
\label{Fig6}
\end{figure*}

Agreement for individual waves does not by itself establish that the calculation behaves correctly when different polarizations and arrival directions are superposed. We therefore construct isotropic stochastic body-wave fields from $100$ P waves and $100$ S waves per realization, with random propagation directions and complex amplitudes. Their relative powers are adjusted to give a P-wave energy fraction $p=1/3$, irrespective of the equal numbers of P and S waves. For isotropic illumination in homogeneous full-space, the expected acceleration ASD is (Eq.~7 in \cite{amann2020site})
\begin{equation}
 \delta a_B(f)=\frac{4\pi G\rho}{3}\sqrt{3p+1}\,
 S_{\xi_x}^{\mathrm{cavity}}(f),
 \label{BodyAnalyticNN}
\end{equation}
where the reference displacement ASD $ S_{\xi_x}^{\mathrm{cavity}}(f)$ is evaluated at the rock surface of the cavity directly above the test mass, since the displacement of rock is not defined at the test mass inside the void. It is normalized to $1\,\mathrm{m}/\sqrt{\mathrm{Hz}}$ for the comparison. With this fixed displacement level, Eq.~\ref{BodyAnalyticNN} has no explicit frequency dependence, providing a simple reference against which even modest numerical biases can be recognized.

In the full-space configuration, the simulated $x$- and $y$-acceleration ASDs fluctuate only slightly around the analytical value [Fig.~\ref{Fig5}(a)--(b)], as expected from the finite stochastic ensemble. The same calculation in a homogeneous half-space, with the cavity now at $250\,\mathrm{m}$ depth, reveals a physically meaningful departure [Fig.~\ref{Fig5}(c)--(d)]. At low frequencies the full-space expression overestimates the numerical acceleration, whereas the two approach one another as frequency increases. In this test the prescribed incident body-wave field is retained, but the gravitational mass distribution is truncated at the free surface. We therefore isolate the influence of the missing overburden on the gravitational integration, rather than attempting to model the reflected body-wave field that would arise from imposing the elastic free-surface boundary condition. The missing material matters most when the seismic wavelength is large compared with the cavity depth, and becomes less influential as that ratio decreases. The comparison therefore identifies the range in which the full-space gravitational approximation remains a useful reference for an underground test mass.

\subsection{Rayleigh waves in a homogeneous half-space}
The preceding tests probe gravitational coupling to body-wave motion, for which the full-space limit is independent of test-mass depth. Rayleigh waves provide a different and complementary test because their displacement is concentrated near the free surface and decays with depth. We use the same homogeneous elastic parameters and a spherical cavity at $250\,\mathrm{m}$ depth, but reduce the integration domain to $6\times6\times3\,\mathrm{km}^3$. Following the propagation parameters in Table~\ref{table1}, the Rayleigh phase velocity ($v_R$) is approximately $1865\,\mathrm{m/s}$, corresponding to a maximum wavelength of about $930\,\mathrm{m}$ at $2\,\mathrm{Hz}$, so the domain still covers several wavelengths. Each of the $500$ realizations contains $100$ Rayleigh waves with random horizontal propagation directions, amplitudes, and phases. Unlike the preceding body-wave calculations, the field now satisfies the free-surface traction conditions through the Rayleigh eigenfunctions, whose evanescent depth dependence is central to the expected gravitational response.

For an isotropic Rayleigh-wave field, the horizontal acceleration ASD at depth $h$ is (Eq.~2 in \cite{amann2020site})
\begin{equation}
 \delta a_R(f)=\sqrt{2}\pi G\rho\gamma R(h,f)
 S_{\xi_z}^{\mathrm{surface}}(f),
 \label{aRNN}
\end{equation}
where $\gamma=0.8$ and the depth-dependent coupling factor is
\begin{equation}
 R(h,f)=
 \frac{-k(1+\zeta)e^{-kh}
 +\frac{2}{3}\left(2ke^{-ah}+\zeta b e^{-bh}\right)}
 {k(1-\zeta)}.
\end{equation}
Here $k=2\pi f/v_R$, $\zeta=\sqrt{a/b}$, and the evanescent decay rates $a$ and $b$ are given in Eq.~\ref{afbf}. The analytical prediction is evaluated with $S_{\xi_z}^{\mathrm{surface}}=1\,\mathrm{m}/\sqrt{\mathrm{Hz}}$, and the simulations are normalized using the vertical surface displacement component.

The two horizontal acceleration components in Fig.~\ref{Fig6} follow the analytical prediction closely, including its non-monotonic frequency dependence. The analytical curve rises and then decreases across the frequency range because the competing terms in the depth-dependent Rayleigh kernel do not decay at identical rates. Reproducing this shape is consequently a stronger test than matching a nearly frequency-independent acceleration level. The agreement shows that the numerical integration captures the combined depth dependence of the Rayleigh-wave gravitational contributions, rather than merely their overall amplitude. The small variations between the simulated curves and the analytical result are consistent with finite stochastic sampling. Together with the body-wave comparisons, this establishes the homogeneous-medium benchmarks needed before examining the full Green's-function wavefield generated by distributed surface forces.
\begin{figure*}[t]
\centering
\includegraphics[width=\textwidth]{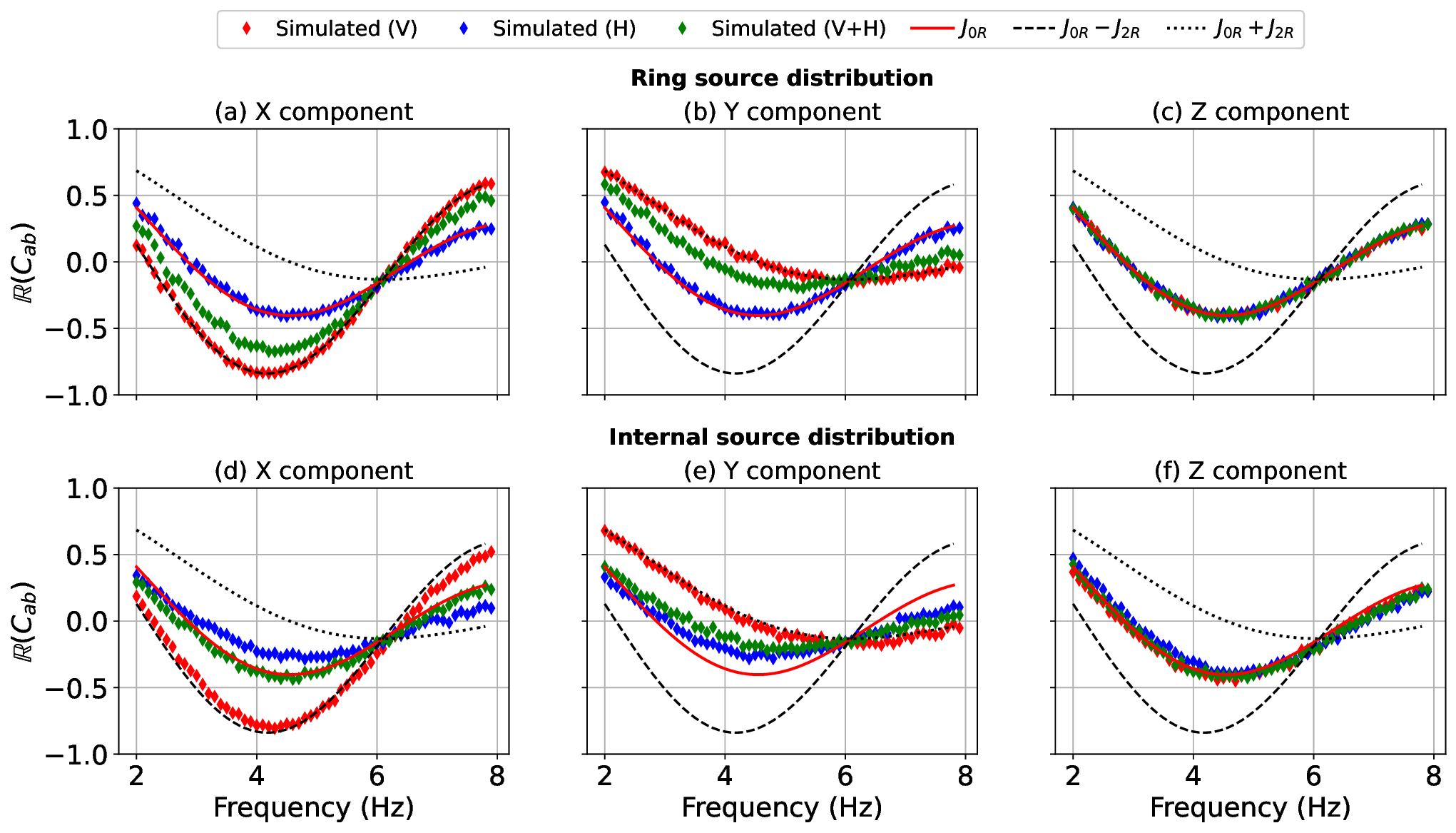}
\caption{Real parts of the normalized component-wise surface displacement correlations between two receivers separated by $250\,\mathrm{m}$ along the $Y$ direction in the homogeneous half-space. The upper row (a)--(c) shows the distant ring-source distribution and the lower row (d)--(f) the internal source distribution. Columns correspond to the $X$, $Y$, and $Z$ displacement components. Red, blue, and green
diamonds denote vertical, horizontal, and combined vertical and horizontal forcing, respectively. The solid red curve represents $J_{0R}$, while the dashed and dotted black curves represent $J_{0R}-J_{2R}$ and $J_{0R}+J_{2R}$. The idealized Rayleigh-wave correlations are more closely reproduced for distant vertical forcing than for the internal source distribution.}
\label{Fig7}
\end{figure*}

\begin{figure*}[h!]
\centering
\includegraphics[width=\textwidth]{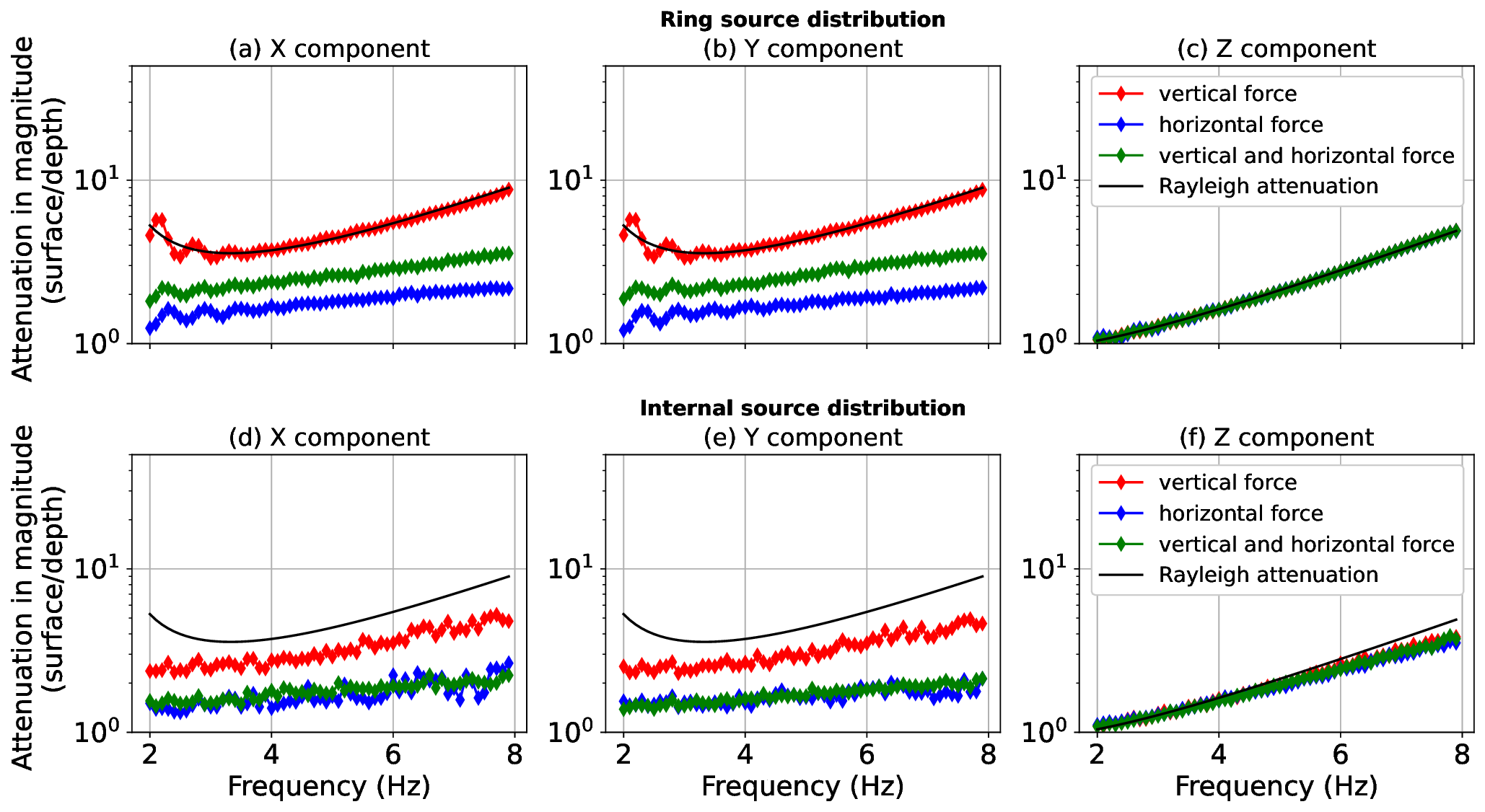}
\caption{Surface-to-depth attenuation of the displacement ASD between the free surface and $250\,\mathrm{m}$ depth in the homogeneous half-space. Panels (a)--(c) show the $X$, $Y$, and $Z$ components for the distant ring sources, while panels (d)--(f) show the corresponding components for the internal sources. Red, blue, and green diamonds indicate vertical, horizontal, and combined forcing. The black curves give the corresponding theoretical attenuation of a pure Rayleigh-wave field. Distant vertical forcing produces predominantly Rayleigh-like depth decay, whereas horizontal forcing and nearby sources generally give weaker attenuation, particularly in the horizontal components.}
\label{Fig8}
\end{figure*}

\subsection{Full wavefield in homogeneous half-space}
The preceding benchmarks relied on idealized body- and Rayleigh-wave fields for which analytical NN expressions are available. We now consider the full displacement field generated by stochastic point forces acting on the free surface of a homogeneous half-space. In this case the \texttt{QSEIS} Green's functions naturally include Rayleigh waves, body waves, and near-field terms within the same realization. This provides a more realistic test of the framework and makes it possible to examine how the spatial distribution and orientation of surface forcing affect the underground wavefield and the resulting NN.

We retain the homogeneous half-space of Table~\ref{table1}, the spherical cavity of radius $20\,\mathrm{m}$ centered at a depth of $250\,\mathrm{m}$, and the integration domain used for the Rayleigh-wave benchmark. Three forcing cases are considered, namely vertical forcing, horizontal forcing, and their combination. To explore the role of source proximity, the forces are distributed according to two geometries. In the first, sources are placed randomly in an annulus with radii between $6000$ and $6500\,\mathrm{m}$, providing approximately azimuthally distributed distant illumination \cite{xie2020improving}. In the second, sources are placed randomly within the horizontal extent of the simulation domain, between $-3$ and $3\,\mathrm{km}$ along both horizontal directions. Each realization contains $100$ sources for the vertical-only and horizontal-only cases, and $100$ of each type when both forcing mechanisms are combined.

\begin{figure*}[h]
\centering
\includegraphics[width=\textwidth]{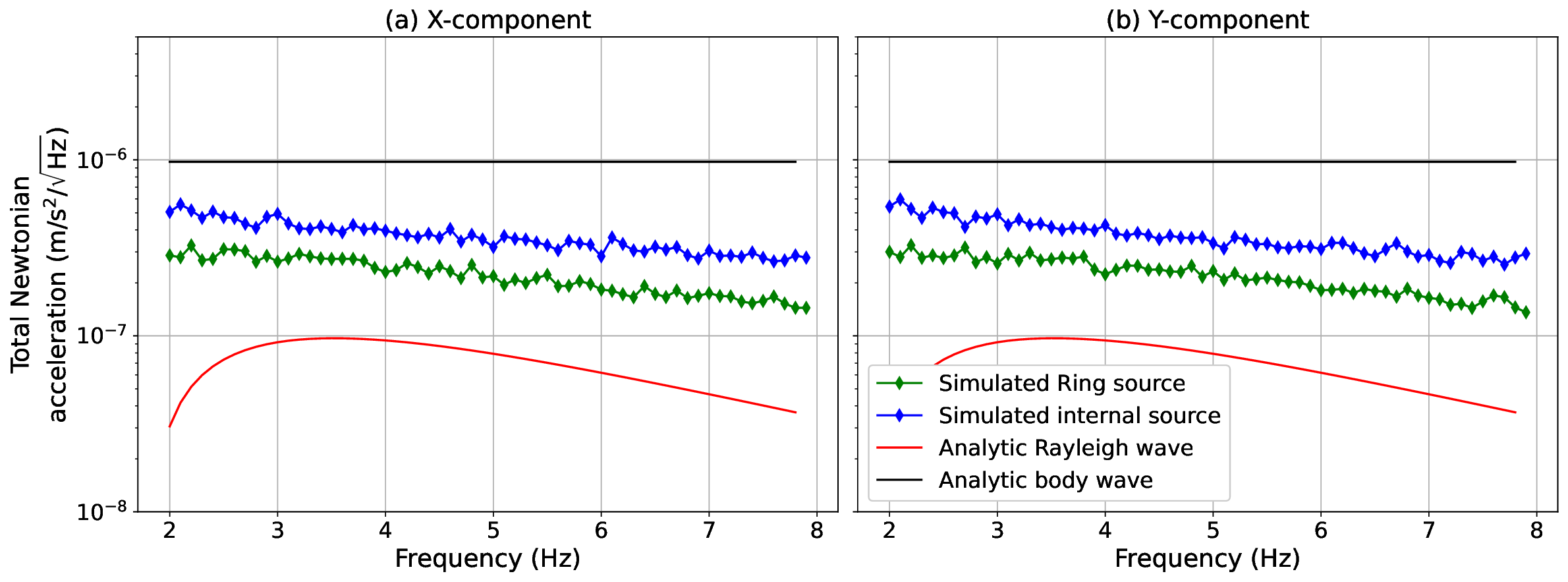}
\caption{Newtonian-acceleration ASDs for the homogeneous half-space full-wavefield simulation with combined vertical and horizontal forcing. Panels (a) and (b) show the $X$ and $Y$ acceleration components at a test mass inside a spherical cavity of radius $20\,\mathrm{m}$ at $250\,\mathrm{m}$ depth. Green and blue diamonds denote the ring and internal source distributions. The red and black curves give the analytical Rayleigh-wave and isotropic body-wave references. The simulated results are normalized to a vertical surface-displacement ASD of $1\,\mathrm{m}/\sqrt{\mathrm{Hz}}$. The Rayleigh-wave reference uses the same vertical surface normalization, whereas the body-wave reference uses a horizontal displacement ASD of $1\,\mathrm{m}/\sqrt{\mathrm{Hz}}$. These curves provide idealized reference behaviors rather than analytical predictions for the mixed wavefields.}
\label{Fig9}
\end{figure*}

We first examine the statistical structure of the displacement field through component-wise correlations between two receivers on the free surface at $(0,0,0)$ and $(0,250\,\mathrm{m},0)$. Figure~\ref{Fig7} summarizes the results for the ring and internal source distributions. The ring geometry, shown in the top row, retains ideal correlation structures established for dominant Rayleigh wavefields \cite{haney2012extension, bettig2001analysis}. For vertical forcing, the horizontal correlations follow the zeroth and second order cylindrical Bessel-function-based Rayleigh-wave forms $J_{0R}-J_{2R}$ and $J_{0R}+J_{2R}$, while the vertical component follows $J_{0R}$. Horizontal forcing instead produces correlations close to $J_{0R}$ in all three components, reflecting the averaging over random force orientations. When both force types are present, the correlations fall between these two limiting behaviors. The internal source distribution, shown in the lower row, preserves the same overall trends but with visibly larger variations from the analytical reference curves. In this case the receivers lie inside the source region, so nearby forces contribute stronger finite-distance and near-field terms, and the assumptions of homogeneous isotropic illumination are less well satisfied.

The same distinction appears in the surface-to-depth attenuation shown in Fig.~\ref{Fig8}, where the displacement amplitudes at the surface and at $250\,\mathrm{m}$ depth are compared at $(x,y)=(0,0)$. For the ring distribution, vertical forcing reproduces the theoretical Rayleigh-wave attenuation rather closely, especially for the vertical component, indicating that distant vertical sources generate a largely Rayleigh-dominated field. Horizontal forcing gives weaker attenuation in the horizontal components, consistent with the additional non-Rayleigh contributions excited by horizontal surface forces. The mixed case again lies between these two behaviors. The internal distribution is different. All three components are attenuated much less strongly, and the frequency dependence is correspondingly weaker. This shows that when the sources are local, the underground field is no longer controlled mainly by the evanescent decay of distant Rayleigh waves.

These differences in the seismic field propagate directly into the Newtonian acceleration. Figure~\ref{Fig9} compares the simulated acceleration ASDs in the $X$ and $Y$ directions for the mixed forcing case with the analytical Rayleigh- and body-wave reference curves introduced earlier. The simulated results are assembled using Eq.~\ref{aNNSim} and scaled with $\mathrm{SF}(f)=1/S_{\xi_z}^{\mathrm{sim}}(f)$, corresponding to a unit vertical-displacement ASD at the surface. The results for both source geometries lie between these two limits, but their relative positions are physically informative. The ring distribution produces the lower NN level and remains closer to the Rayleigh-wave prediction, whereas the internal distribution gives a larger acceleration and approaches the body-wave reference more closely. This behavior is consistent with the attenuation results. After normalizing to the same vertical surface displacement ASD, the stronger surface-to-depth attenuation of the ring distribution leaves a weaker underground field near the cavity, while the internal source distribution maintains comparatively stronger motion at depth. Even in the same homogeneous half-space, the predicted NN therefore depends not only on the elastic medium, but also on how the ambient wavefield is generated. This provides the transition to the layered application in the next section, where both the geology and the source distribution influence the underground seismic field.

\section{Application to a layered geological model}
\label{layeredNN}
The preceding benchmarks established the accuracy of the NN calculation in homogeneous media. We now examine how geological stratification modifies the seismic field surrounding an underground test mass and its gravitational coupling. The model is motivated by observations at Terziet in the Euregio--Meuse--Rhine region, a candidate site for ET \cite{koley2022surface}. We retain the integration domain, the spherical cavity of radius $20\,\mathrm{m}$ centered at $250\,\mathrm{m}$ depth, and the ring and internal source distributions of the preceding full-wavefield study. Each configuration uses $500$ realizations containing $100$ vertical and $100$ horizontal surface forces. Only the geological properties are changed, as listed in Table~\ref{table2}.
\begin{table}[t]
\centering
\caption{Parameters of the illustrative layered model. Depths are in km, velocities in km/s, and density in kg/m$^3$.}
\label{table2}
\small
\setlength{\tabcolsep}{3pt}
\begin{tabular}{@{}c c c c c c@{}}
\hline
Depth & $v_p$ & $v_s$ & $\rho$ & $Q_p$ & $Q_s$ \\
\hline
0.000--0.030 & 1.000 & 0.500 & 1743.0 & 100 & 50 \\
0.030--0.120 & 3.000 & 1.500 & 2294.0 & 250 & 125 \\
0.120--0.300 & 4.500 & 2.500 & 2539.0 & 400 & 200 \\
0.300--1.000 & 5.000 & 3.000 & 2606.0 & 600 & 300 \\
1.000--5.000 & 5.800 & 3.360 & 2720.0 & 900 & 450 \\
5.000--$\infty$ & 6.000 & 3.750 & 2800.0 & 1200 & 600 \\
\hline
\end{tabular}
\end{table}

\begin{figure}[t]
\centering
\includegraphics[width=0.90\columnwidth]{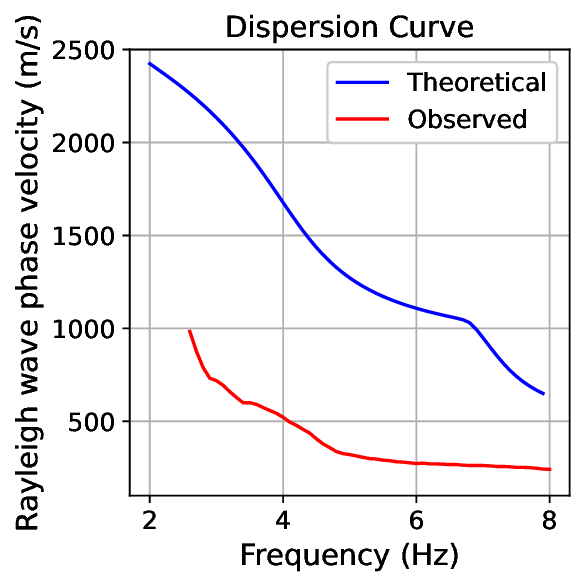}
\caption{Rayleigh-wave phase-velocity dispersion at Terziet. The red curve shows the observed dispersion \cite{koley2022surface}, while the blue curve gives the prediction for the illustrative layered model in Table~\ref{table2}. Their pronounced difference shows that the adopted layer parameters are not a site-calibrated solution.}
\label{Fig10}
\end{figure}

The shallow low-velocity layer and the transition to faster rock at depth are intended to reflect the strong contrast between surface and borehole seismic amplitudes observed at Terziet \cite{koley2022surface}. The thickness and S-wave velocity of the uppermost layer are guided by the measured horizontal-to-vertical spectral-ratio peak near $4\,\mathrm{Hz}$. These choices do not, however, result from a dedicated parameter estimation from the measured Rayleigh wave dispersion at the site. Figure~\ref{Fig10} makes this limitation explicit. The theoretical Rayleigh-wave dispersion for the adopted model is substantially faster than the observed curve across the displayed frequency band. The layered model is thus an illustrative test of the numerical framework, not a calibrated description of the site \cite{koley2018seismic,koley2022surface}. Keeping this distinction in mind is essential when comparing the simulated attenuation and NN with observations.

\begin{figure*}[t]
\centering
\includegraphics[width=0.96\textwidth]{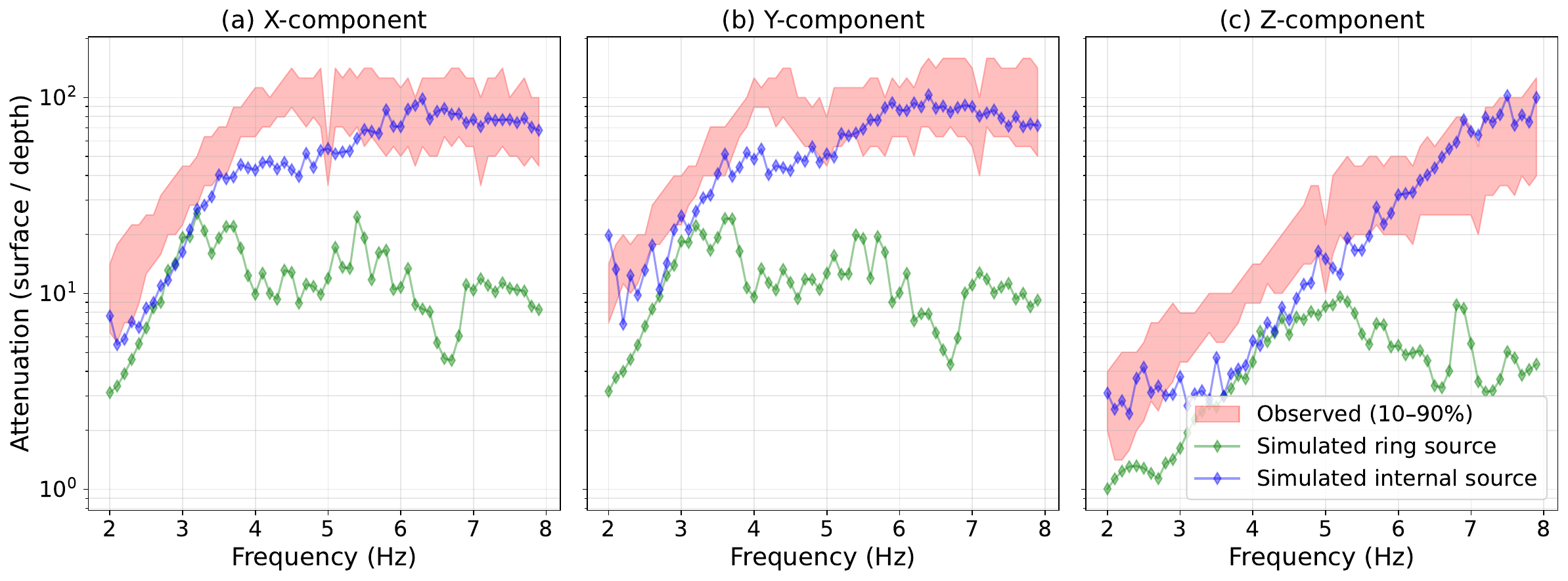}
\caption{Surface-to-depth displacement attenuation between the surface and $250\,\mathrm{m}$ depth. Panels (a)--(c) show the East ($X$), North ($Y$), and vertical ($Z$) components. Red bands denote the measured $10^{\mathrm{th}}$--$90^{\mathrm{th}}$ percentile ranges at Terziet, while blue and green diamonds represent the internal- and ring-source simulations, respectively. The internal-source distribution follows the observed attenuation more closely, whereas the ring-source distribution predicts markedly weaker attenuation at higher frequencies.}
\label{Fig11}
\end{figure*}

Even an imperfectly constrained model can reveal how the assumed seismic sources affect the underground wavefield. Figure~\ref{Fig11} compares the observed surface-to-depth attenuation at Terziet with the two source distributions in the layered medium. The internal-source configuration follows the measured trends reasonably well over much of the frequency band, although noticeable discrepancies remain. In contrast, the ring-source geometry predicts much weaker attenuation, particularly at higher frequencies. For the same surface displacement amplitude, it would therefore produce a substantially larger underground displacement. Interestingly, this ordering is opposite to that found in the homogeneous half-space (Fig.~\ref{Fig8}), where distant vertical sources produced stronger Rayleigh-like depth decay. Stratification changes the relative contributions of the wave types reaching the surface and underground receivers, so source distance, intrinsic attenuation, and geological structure cannot be considered independently. The attenuation ratio is consequently a property of the excited wavefield as well as of the medium. The partial agreement of the internal-source attenuation with observations, despite the substantial dispersion mismatch in Fig.~\ref{Fig10}, also shows why matching this ratio alone does not establish that the geological model is reliable. Therefore, besides the observed surface--depth attenuation, it is recommended to add other observable constraints like wavefield correlation between surface seismometers, dispersion curves in order to improve the uniqueness and reliability of the NN estimate.  

\begin{figure*}[t]
\centering
\includegraphics[width=0.98\textwidth]{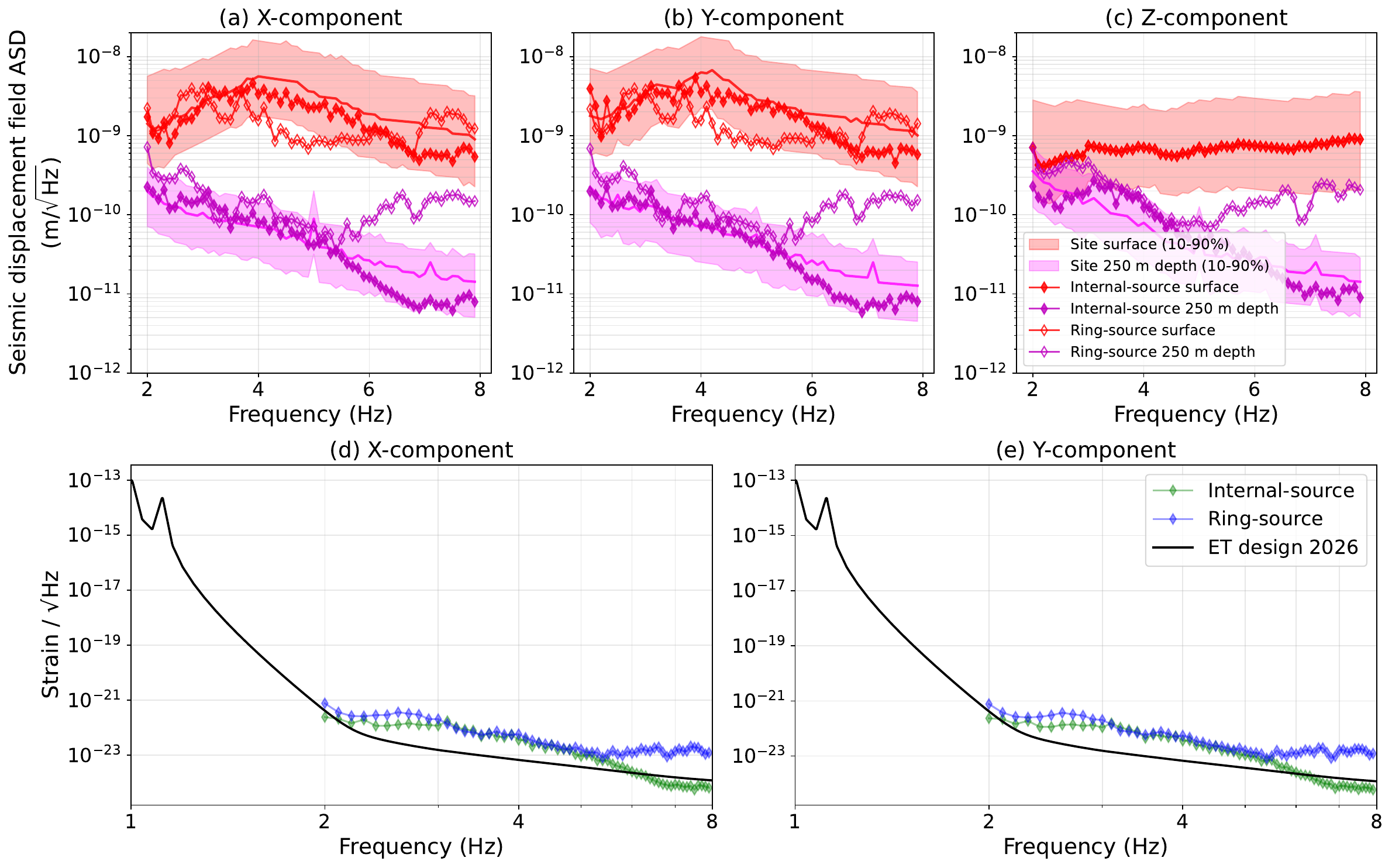}
\caption{Site-normalized seismic displacement and corresponding NN strain for the layered model. Panels (a)--(c) compare the simulated and measured displacement ASDs in the $X$, $Y$, and $Z$ directions. Red and magenta bands show the measured $10^{\mathrm{th}}$--$90^{\mathrm{th}}$ percentile ranges at the surface and $250\,\mathrm{m}$ depth, respectively. Filled diamonds denote internal-source simulations and open diamonds denote ring-source simulations, with red symbols for surface receivers and magenta symbols for underground receivers. Both simulations are normalized to the measured median vertical surface ASD. Panels (d) and (e) show the resulting equivalent NN strain ASDs for the $X$ and $Y$ directions, assuming a $10\,\mathrm{km}$ interferometer arm. Green and blue diamonds represent the internal- and ring-source predictions, respectively, and the black curve is the ET design sensitivity labeled 2026.}
\label{Fig12}
\end{figure*}

To assess the impact of geology and source distribution on NN, the simulated seismic fields must also be placed on the measured seismic amplitude scale. In the previous benchmarks, we normalized the simulated wavefield ensemble so that the vertical displacement ASD at $(0,0)$ on the free surface is $1.0\,\mathrm{m}/\sqrt{\mathrm{Hz}}$. However, for site specific observations, where ASD of the surface and underground displacement field is available, We normalize the simulated ASDs for both source configurations to the median vertical surface displacement ASD at the site (Terziet). The observed ASDs are typically of order $10^{-9}\,\mathrm{m}/\sqrt{\mathrm{Hz}}$. The common scale factor defined in Eq.~\ref{aNNSim} is applied to every displacement and acceleration component. Therefore, agreement with the vertical surface spectrum is imposed by construction, while the other surface components (East and North) and the underground spectra provide independent checks of the wavefield simulation. Figure~\ref{Fig12}(a)--(c) shows that the internal-source configuration generally follows these measurements more closely, although it underestimates parts of the horizontal surface and underground spectra above about $5\,\mathrm{Hz}$. Contrastingly, the ring-source configuration overestimates the underground amplitudes at higher frequencies, and in some cases by more than an order of magnitude. This comparison illustrates how different underground predictions can arise from the same layered model even after the surface displacement has been normalized identically.

The same site-based normalization is used to convert the simulated Newtonian acceleration to an equivalent strain ASD for a $10\,\mathrm{km}$ interferometer arm, following Eq.~\ref{eqn39}. Figures~\ref{Fig12}(d) and (e) show predictions above the plotted ET design sensitivity over a substantial part of $2$--$8\,\mathrm{Hz}$. The ring-source estimate remains above the target toward higher frequencies, whereas the internal-source estimate falls below it near the upper end of the band. These curves should not be interpreted as definitive site-specific noise budgets, particularly given the dispersion mismatch in Fig.~\ref{Fig10} and the remaining spectral discrepancies in Fig.~\ref{Fig12}(a)--(c). Rather, they demonstrate why reproducing a single surface displacement component, or even an approximate surface-to-depth attenuation, cannot uniquely determine the gravitational field at an underground test mass. Reliable NN predictions ultimately require the geology and seismic-source statistics to be constrained jointly by dispersion, depth-dependent amplitudes, and spatial correlations, with the remaining uncertainty assessed across plausible models.

\section{Discussion and Conclusions}
\label{SecDiscussion}

The analytical benchmarks demonstrate that \texttt{pySeisNN} accurately evaluates the gravitational coupling of prescribed seismic displacement fields. The deterministic P- and S-wave tests establish the accuracy of the adaptive integration for spherical and cuboidal cavities, while the stochastic body- and Rayleigh-wave calculations reproduce the corresponding analytical predictions. The full-wavefield simulations, however, reveal a challenge that numerical accuracy alone cannot resolve. Even in a homogeneous half-space, changing the distribution and orientation of surface sources modifies the spatial correlations, surface-to-depth attenuation, and ultimately the NN experienced by an underground test mass. Reliable predictions therefore depend as much on the seismic field supplied to the gravitational calculation as on the accuracy of the integration itself.

This distinction becomes particularly important in layered media. Our illustrative model, motivated by seismic observations at Terziet, produces substantially different underground displacement and NN estimates for the ring and internal source distributions despite identical geological properties and surface normalization. Notably, the distant ring produces stronger attenuation in the homogeneous half-space, whereas the layered model exhibits the opposite tendency at higher frequencies. The internal-source configuration reproduces the measured attenuation more closely, but neither this agreement nor the imposed match to the vertical surface displacement establishes a unique or reliable site model. Indeed, the adopted layering does not fully reproduce the observed Rayleigh-wave dispersion. A credible site-specific estimate must therefore constrain the geology and seismic-source statistics jointly, using complementary observations such as dispersion, horizontal-to-vertical spectral ratios, spatial correlations, and surface-to-depth coherence. Exploring ensembles of models compatible with these measurements would also provide a basis for quantifying the uncertainty in NN predictions. Such an analysis is beyond the scope of this study, but the ability to reuse layered Green's functions across large stochastic ensembles makes it a natural application of the framework.

More detailed wave-propagation models are necessary when lateral heterogeneity, irregular interfaces, topography, or scattering from underground excavations become important. Three-dimensional solvers such as \texttt{SPECFEM3D} \cite{komatitsch1998spectral} can represent these effects, but their computational cost makes extensive stochastic studies difficult. Storing displacement histories at the many integration points needed for a separate gravitational calculation introduces substantial input--output and storage demands. On-the-fly NN integration reduces this burden \cite{harms2015transient}, although the wave-propagation cost remains, particularly for meshes that require very small elements around cavities. Such elements can limit the global time step, and local time stepping cannot presently be combined with the on-the-fly gravitational integration in the implementation considered here. Repeating these simulations across hundreds of wavefield realizations, or the larger ensembles envisaged for machine-learning-based NN subtraction \cite{kelleter2026nnnn}, is consequently demanding. We therefore regard the layered and three-dimensional approaches as complementary. \texttt{pySeisNN} can efficiently explore plausible elastic structures and source configurations, while selected cases can be examined with three-dimensional simulations to assess the additional influence of lateral structure and cavity scattering.

The principal outcome of this work is thus both numerical and physical. By combining frequency-domain Green's functions for layered media, stochastic surface forcing, and cavity-sensitive adaptive gravitational integration for spherical, cuboidal, and multiple cavities, \texttt{pySeisNN} provides a validated and computationally practical framework for underground NN studies. Equally importantly, the simulations show that reproducing a reference surface displacement level is not sufficient to determine the gravitational disturbance at depth. Progress toward reliable ET noise projections will require observationally constrained seismic models, explicit treatment of their uncertainties, and targeted high-fidelity calculations where the assumptions of one-dimensional layering are no longer adequate.

\bmhead{Acknowledgements}
Computational resources have been provided by the Consortium des Équipements de Calcul Intensif (CÉCI), funded by the Fonds de la Recherche Scientifique de Belgique (F.R.S.-FNRS) under Grant No. 2.5020.11 and by the Walloon Region. The authors also acknowledge the contribution of internal reviewers within the Einstein Telescope collaboration for constructive comments towards improving the manuscript.

\section*{Declarations}
\begin{itemize}
\item Funding\\
Soumen Koley acknowledges financial support from the IISN-ET-2024 grant and the Fonds de la Recherche Scientifique (F.R.S.–FNRS). Fred Nguyen and Hadrien Michel acknowledge support from the ET-GEO project funded by SPW-EER. Fred Nguyen and Maxime Fays acknowledge funding from the LiDGE project through the Fonds Spéciaux à la Recherche – Support Research Actions – STEMA.
\item Conflict of interest/Competing interests\\
Not Applicable
\item Ethics approval and consent to participate\\
Not Applicable
\item Consent for publication\\
Not Applicable
\item Data availability\\
Not Applicable
\item Materials availability\\
Not Applicable
\item Code availability\\
This manuscript has associated code/software in a data repository which is publicly available under the GNU General Public License 3.0 at https://github.com/soumenkoley/pySeisNN.
\item Author contribution\\
Not Applicable
\end{itemize}

\begin{appendices}
\section{Semi-analytical integrals for simple cavity geometries}
\label{semi_analytic_cavity}

The deterministic benchmarks use a test mass at the origin of a homogeneous medium with density $\rho$. The finite outer integration volume is a cuboid $V_{\rm out}=[-L,L]\times[-B,B]\times[-C,C]$, from which either a spherical cavity of radius $R_{\rm cav}$ or a cuboidal cavity $V_{\rm cav}=[-a,a]\times[-b,b]\times[-c,c]$ is removed. We consider the plane waves $P_x$, $SH_x$, and $SH_y$, with propagation and polarization directions $(x,x)$, $(x,y)$, and $(y,x)$, respectively. Their displacement fields have the form $\boldsymbol\xi=\xi_0e^{ikq}\hat{\mathbf e}_j$, with $k=k_P$ or $k_S$ and $q=x$ or $y$ as appropriate. The wave frequency is implicit below.

Writing $\mathbf R=(x,y,z)$ and $R=|\mathbf R|$, the component of the dipole-volume integral parallel to the polarization is
\begin{equation}
 H_j^V(k,q)=\int_V e^{ikq}
 \left(\frac{1}{R^3}-3\frac{R_j^2}{R^5}\right)\,dV.
 \label{eq:app_Hdef}
\end{equation}
For each wave type, the separate dipole, outer-surface, and total accelerations can then be written as
\begin{align}
 \delta a_{{\rm dip},j}&=G\rho\xi_0\left(H_j^{\rm out}-H_j^{\rm cav}\right),\nonumber\\
 \delta a_{{\rm surf},j}&=G\rho\xi_0\,S_j^{\rm out},\nonumber\\
 \delta a_j&=G\rho\xi_0\left(H_j^{\rm out}-H_j^{\rm cav}+S_j^{\rm out}\right),
 \label{eq:app_decomposition}
\end{align}
where the outer-boundary term, with outward normal $\mathbf n$, is
\begin{equation}
 S_j^{\rm out}=-\int_{\partial V_{\rm out}}e^{ikq}
 \frac{n_jR_j}{R^3}\,dS.
 \label{eq:app_outer_surface}
\end{equation}
As in the main-text formulation, no separate physical cavity-wall term is added for the evacuated cavity. Its effect is included by removing $V_{\rm cav}$ from the dipole integration volume.

\subsection{Reduced integrals for a rectangular volume}

The useful reduction follows from the distributional identity
\begin{equation}
 \frac{1}{R^3}-3\frac{R_j^2}{R^5}
 =\frac{\partial}{\partial R_j}
  \left(\frac{R_j}{R^3}\right)
 -\frac{4\pi}{3}\delta(\mathbf R).
 \label{eq:app_distribution_identity}
\end{equation}
Define two functions obtained by integrating analytically over the transverse coordinates,
\begin{align}
 Q_{u,v}(s)
 &=\int_{-u}^u\!dt\int_{-v}^v\!
 \frac{s\,dw}{(s^2+t^2+w^2)^{3/2}}\nonumber\\
 &=4\tan^{-1}\!\left(
 \frac{uv}{s\sqrt{s^2+u^2+v^2}}\right),\quad s>0,
 \label{eq:app_Qdef}\\
 F_{u,v}(s)
 &=\int_{-v}^v\!\frac{2u\,dw}{(s^2+u^2+w^2)^{3/2}}\nonumber\\
 &=\frac{4uv}{(s^2+u^2)\sqrt{s^2+u^2+v^2}}.
 \label{eq:app_Fdef}
\end{align}
Here $Q_{u,v}(s)$ is the integral of $s/R^3$ over a centred rectangle with half-widths $u$ and $v$, and $F_{u,v}(s)$ is the sum of the corresponding normal-flux integrals over the two faces at $\pm u$ after integration over the coordinate of half-width $v$. The functions satisfy $Q_{u,v}(0^+)=2\pi$ and $F_{u,v}(-s)=F_{u,v}(s)$.

For the outer cuboid the dipole-volume integrals reduce to
\begin{align}
 H_{P_x}^{\rm out}
 ={}&2Q_{B,C}(L)\cos(k_PL)
 -\frac{4\pi}{3}\nonumber\\
 &+2k_P\int_0^L\!\sin(k_Px)Q_{B,C}(x)\,dx,
 \label{eq:app_P_outer}\\
 H_{SH_x}^{\rm out}
 ={}&2\int_0^L\!\cos(k_Sx)F_{B,C}(x)\,dx
 -\frac{4\pi}{3},
 \label{eq:app_SHxouter}\\
 H_{SH_y}^{\rm out}
 ={}&2\int_0^B\!\cos(k_Sy)F_{L,C}(y)\,dy
 -\frac{4\pi}{3}.
 \label{eq:app_SHyouter}
\end{align}
The physical outer-surface contributions are reduced independently to
\begin{align}
 S_{P_x}^{\rm out}
 &=-2Q_{B,C}(L)\cos(k_PL),
 \label{eq:app_SPouter}\\
 S_{SH_x}^{\rm out}
 &=-2\int_0^L\!\cos(k_Sx)F_{B,C}(x)\,dx,
 \label{eq:app_SSHxouter}\\
 S_{SH_y}^{\rm out}
 &=-2\int_0^B\!\cos(k_Sy)F_{L,C}(y)\,dy.
 \label{eq:app_SSHyouter}
\end{align}
Thus every outer-surface term is either analytic or a single one-dimensional quadrature, rather than a two-dimensional surface integral. The singular contributions $-4\pi/3$ in the volume terms arise because the outer cuboid contains the test mass.

\subsection{Removed cavity volume}

For a cuboidal cavity, the same rectangular formulas apply after replacing $(L,B,C)$ by $(a,b,c)$. Explicitly,
\begin{align}
 H_{P_x}^{\rm cav}
 ={}&2Q_{b,c}(a)\cos(k_Pa)
 -\frac{4\pi}{3}\nonumber\\
 &+2k_P\int_0^a\!\sin(k_Px)Q_{b,c}(x)\,dx,
 \label{eq:app_Pcavcub}\\
 H_{SH_x}^{\rm cav}
 ={}&2\int_0^a\!\cos(k_Sx)F_{b,c}(x)\,dx
 -\frac{4\pi}{3},
 \label{eq:app_SHxcavcub}\\
 H_{SH_y}^{\rm cav}
 ={}&2\int_0^b\!\cos(k_Sy)F_{a,c}(y)\,dy
 -\frac{4\pi}{3}.
 \label{eq:app_SHycavcub}
\end{align}
For a spherical cavity, the removed-volume integrals are analytic. With $\alpha_P=k_PR_{\rm cav}$ and $\alpha_S=k_SR_{\rm cav}$, they are
\begin{align}
 H_{P_x}^{\rm cav,sph}
 &=4\pi\left[
 \frac{2\cos\alpha_P}{\alpha_P^2}
 -\frac{2\sin\alpha_P}{\alpha_P^3}
 +\frac23\right],
 \label{eq:app_sphere_P}\\
 H_{SH_x}^{\rm cav,sph}
 &=4\pi\left[
 \frac{\sin\alpha_S-\alpha_S\cos\alpha_S}{\alpha_S^3}
 -\frac13\right].
 \label{eq:app_sphere_SH_volume}
\end{align}
Both cavity-volume expressions tend to zero in the long-wavelength limit, as expected from the angular cancellation of the dipole kernel in a sphere. These are the \emph{removed-volume dipole contributions}, not the complete acceleration.

\subsection{Total Newtonian acceleration}

The separate volume and outer-surface terms above are used when validating the numerical integration. Their sum also provides a useful check, since the outer-face contributions generated by integration by parts cancel the physical outer-surface terms. For $P_x$ excitation, the dimensionless total accelerations become
\begin{align}
 \frac{\delta a_{P_x}^{\rm sph}}{G\rho\xi_0}
 &=2k_P\int_0^L\!\sin(k_Px)Q_{B,C}(x)\,dx
 \nonumber\\[-2pt]
 &\quad-\frac{4\pi}{3}-H_{P_x}^{\rm cav,sph},
 \label{eq:app_totalPsph}\\
 \frac{\delta a_{P_x}^{\rm cub}}{G\rho\xi_0}
 &=2k_P\left[
 \int_0^L\!\sin(k_Px)Q_{B,C}(x)\,dx
 \right.\nonumber\\
 &\qquad\left.-\int_0^a\!\sin(k_Px)Q_{b,c}(x)\,dx
 \right]\nonumber\\
 &\quad-2Q_{b,c}(a)\cos(k_Pa).
 \label{eq:app_totalPcub}
\end{align}
For shear-wave excitation, only the removed-cavity boundary representation remains,
\begin{align}
 \frac{\delta a_{SH_x}^{\rm sph}}{G\rho\xi_0}
 &=-4\pi\frac{\sin\alpha_S-\alpha_S\cos\alpha_S}{\alpha_S^3},
 \label{eq:app_sphere_SH}\\
 \frac{\delta a_{SH_x}^{\rm cub}}{G\rho\xi_0}
 &=-2\int_0^a\!\cos(k_Sx)F_{b,c}(x)\,dx,
 \label{eq:app_SHx_cub}\\
 \frac{\delta a_{SH_y}^{\rm cub}}{G\rho\xi_0}
 &=-2\int_0^b\!\cos(k_Sy)F_{a,c}(y)\,dy.
 \label{eq:app_SHy_cub}
\end{align}
In particular, $\delta a_{SH_x}^{\rm sph}/(G\rho\xi_0)\to-4\pi/3$ as $\alpha_S\to0$. This limit applies to the complete acceleration, whereas the spherical cavity-volume dipole contribution in Eq.~\eqref{eq:app_sphere_SH_volume} tends to zero.

\begin{table}[!b]
\centering
\caption{Remaining one-dimensional numerical quadratures for the separate dipole and outer-surface terms and their sum. ``Closed'' denotes an analytic expression without numerical integration.}
\label{tab:app_semi_analytic}
\begin{tabular}{@{}llccc@{}}
\hline
Cavity & Wave & Dipole & Surface & Total \\
\hline
Sphere & $P_x$ & $1$ & Closed & $1$ \\
Sphere & $SH_x$ & $1$ & $1$ & Closed \\
Cuboid & $P_x$ & $2$ & Closed & $2$ \\
Cuboid & $SH_x$ & $2$ & $1$ & $1$ \\
Cuboid & $SH_y$ & $2$ & $1$ & $1$ \\
\hline
\end{tabular}
\end{table}

\end{appendices}

\bibliography{bibFile}

\end{document}